\documentclass[%
 reprint,
 amsmath,amssymb,
 aps,
]{revtex4-2}

\usepackage{graphicx}%
\usepackage{dcolumn}%
\usepackage{bm}%
\usepackage{hyperref}%

\usepackage{xcolor}
\usepackage{booktabs}
\usepackage{tikz}
\usetikzlibrary{arrows.meta,shapes,positioning,calc}

\newcommand{\dd}{\mathrm{d}}
\newcommand{\Mc}{\mathcal{M}_c}
\newcommand{\Fcal}{\mathcal{F}}
\newcommand{\Msol}{M_{\odot}}
\newcommand{\Kf}{\mathcal{K}_f}
\newcommand{\R}{\mathbb{R}}

\DeclareMathOperator{\STFT}{STFT}
\DeclareMathOperator{\sgn}{sgn}

\renewcommand\phi{\varphi}

\def\R{{\mathbb R}}

\def\Mc{{\mathcal M}_c}
\def\Msol{M_{\odot}}

\begin{document}

\preprint{APS/123-QED}

\title{LISA time-frequency response for frequency-domain waveforms: an application to stellar-mass black hole binaries}

\author{Ga\"{e}l Servignat$^1$}
\email{servignat@apc.in2p3.fr}
\author{Saptarshi Ghosh$^{1,2}$}%
\author{Quentin Baghi$^1$}%
\affiliation{ 
$^{1}$Universit\'e Paris Cit\'e, CNRS, Astroparticule et Cosmologie, F-75013 Paris, France
}%
\affiliation{$^{2}$Department of Physics, National University of Singapore, 21 Lower Kent Ridge Rd, Singapore 119077
}%

\date{December 16, 2026}%

\begin{abstract}
We present a formalism that allows to compute an approximate Short Time Fourier Transform (STFT) of a frequency-domain signal represented in amplitude-phase form.
The formalism takes advantage of a Taylor expansion of the amplitude and phase to recover a Fresnel kernel-like formalism, which is then extended to modulated and delayed signals.
The frequency-domain nature of the signal allows to decouple the time-domain impact of modulations and delays on the signal from the signal itself. 
It is then applied to the response function of the Laser Interferometer Space Antenna (LISA) which allows to compute the instrument's response directly in the STFT space. We finally
employ an approximate Time Delay Interferometry (TDI) algorithm to get the full output. This allows to test the formalism in the context of Bayesian parameter estimation (PE) of stellar black
hole binaries as seen by LISA, and we validate the formalism performing PE on the so-called Mojito Light dataset, where sources range from SNR of $\approx8$ to $19$. Taking advantage of JAX and GPU acceleration we are able to reach satisfactory
convergence within 1 to 2hrs for all sources.
\end{abstract}

\maketitle

\begin{figure*}
    \centering
    \includegraphics[width=\textwidth]{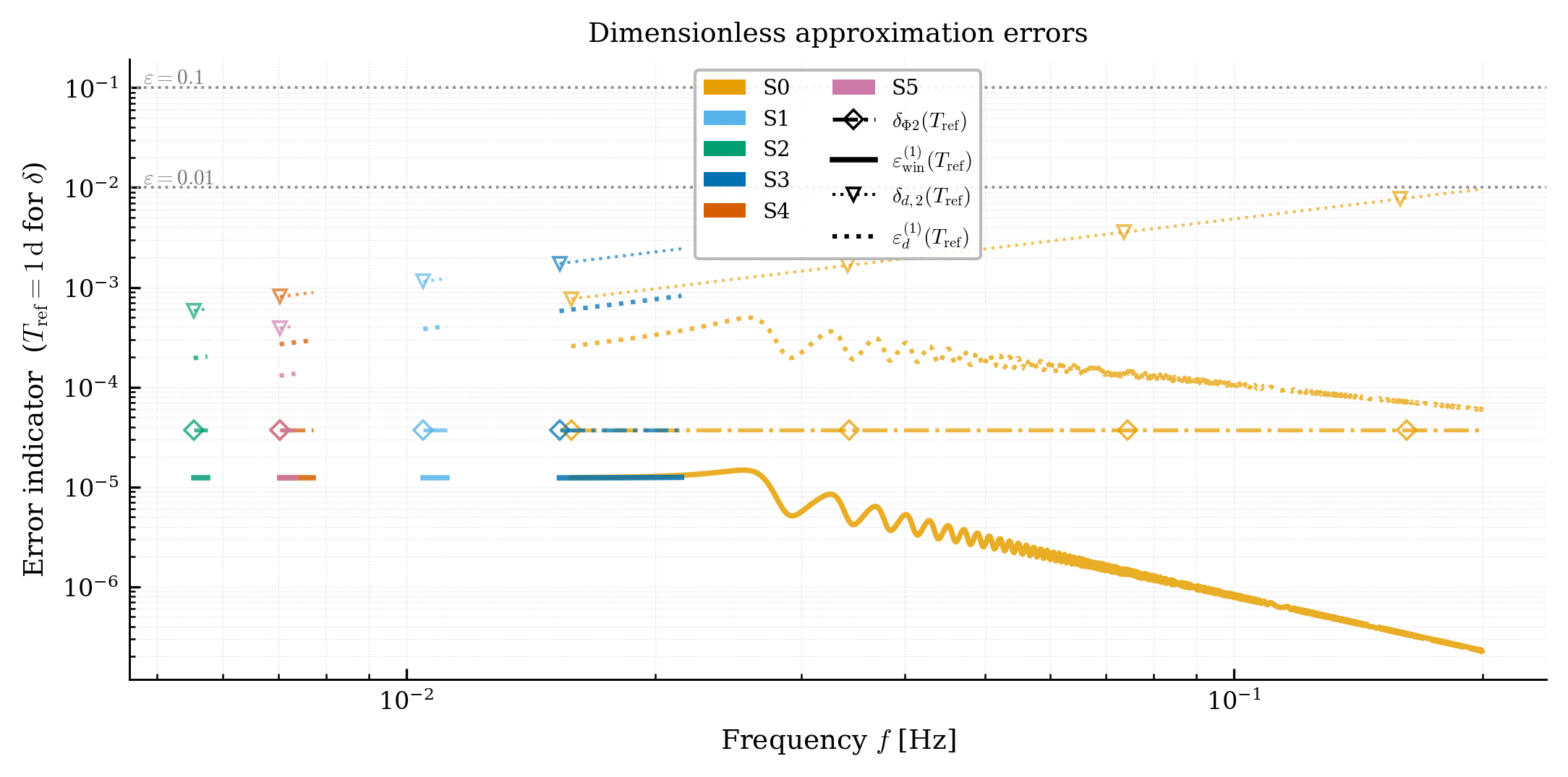}
    \caption{%
    STFT-specific windowed error indicators for the six Mojito Light sources
    (one colour per source).
    Modulation error (from linearizing $F$):
    solid $=\epsilon_{\mathrm{win}}^{(1)}=\tfrac{1}{2}|F''/F|\,|\widehat J_2^{(d_1)}/\widehat J_0^{(d_1)}|$
    (Fresnel-weighted, Eq.~\eqref{eq:eps_win1});
    dash-dot with diamonds $=\delta_{\Phi,2}=\tfrac{1}{2}(T_\mathrm{ref}/2)^2|F''/F|$
    (Lagrange upper bound, Eq.~\eqref{eq:delta_Phi2}).
    Delay error (from linearizing $d$):
    dotted $=\epsilon_d^{(1)}$ (Eq.~\eqref{eq:eps_d1});
    dotted with triangles $=\delta_{d,2}$ (Eq.~\eqref{eq:delta_d2}).
    All evaluated at $\tau\simeq t_f$ and $T_\mathrm{ref}=1\,\mathrm{d}$.
    The delay estimates exceed the modulation estimates by the factor
    $2\pi f|d_{\mathrm{sky,max}}|$ (Eq.~\eqref{eq:delay_ratio}).}
    \label{fig:timescale_hierarchy}
\end{figure*}

\section{\label{sec:intro}Introduction}

The Laser Interferometer Space Antenna (LISA)~\cite{AmaroSeoane2017,AmaroSeoane2023} will
open a new observational window on the gravitational-wave Universe in the millihertz
frequency band.  Among its key sources are stellar-mass black hole binaries (SBHBs):
pairs of stellar-mass black holes locked in a slow early inspiral that radiates
gravitational waves at millihertz frequencies for years to decades before the pair sweeps
upward to the LIGO\,/\,Virgo\,/\,Kagra frequency range and merges~\cite{Abbott2023}.
By observing these systems long before their final coalescence, LISA will directly probe
the astrophysics of stellar-mass black holes.  Understanding which physical processes give
birth to merging black hole pairs --- whether through the evolutionary path of isolated
massive-star binaries or through dynamical capture and hardening in dense star clusters
--- and constraining the distributions of black hole masses and spins as well as the
cosmic merger rate as a function of redshift, are among the primary science objectives of
the LISA mission~\cite{Colpi2024}.
This multiband scenario~\cite{Sesana2016,Vitale2016,Klein2022,Muttoni2022} further enables joint detection and
parameter estimation across two generations of gravitational-wave observatories: LISA's
years-long early-inspiral observation provides precise mass measurements and early sky
localization that complement and strengthen the ground-based merger detection.
The detectability and parameter-estimation prospects of SBHBs with LISA have been
characterized in recent Bayesian studies
\cite{Toubiana2020,Buscicchio2021,Digman2022,Bandopadhyay2023,BandopadhyayMoore2024GPU,Bandopadhyay2024}.
These signals are quasi-monochromatic and long-lived, accumulating signal-to-noise ratio
over months to years, and extracting source parameters from them requires accurate and
computationally tractable waveform models that can be evaluated rapidly at every step of a
Bayesian inference run.

Matched-filter parameter estimation for LISA naturally operates in the time-frequency (TF)
plane: the Short-Time Fourier Transform (STFT), or alternatively a wavelet-domain
decomposition, provides a compact representation in which the GW signal traces a slowly
evolving track whose local properties --- instantaneous frequency, amplitude modulation
from the rotating antenna pattern, and sky-position delay --- encode the source parameters.
Time-frequency likelihoods for LISA have been developed by Digman \& Cornish
\cite{Cornish2020,Digman2022} using the WDM transform~\cite{Necula2012} for SBHB parameter estimation.
However, state-of-the-art frequency-domain waveform models such as
IMRPhenomD~\cite{Husa2016,Khan2016} are not directly usable within the TF framework.
A na\"{i}ve approach must first invert the frequency-domain waveform to the time domain
and then numerically recompute the STFT, a step that must be repeated at every likelihood
evaluation and therefore dominates the inference cost. This is tractable in the context of
LIGO-Virgo-Kagra (LVK) detections because the signal is very short, but the length of SBHB signals in LISA
completely crushes any hope to apply the na\"{i}ve approach in this context.

To address this issue, we derive in this paper an analytic approximation to the STFT of the LISA response,
working entirely with the frequency-domain waveform in amplitude-phase form, without
first building a time-domain signal.  The key observation is that around each
time-frequency pixel the waveform phase is well approximated by a quadratic polynomial,
turning the STFT integral into a Fresnel-type kernel whose characteristic scale is set by
the local chirp timescale.  The LISA single-link response --- involving a slowly varying
antenna-pattern modulation and a geometric sky-projection delay --- is then handled by
linearizing both quantities over each analysis window, yielding closed-form Fresnel
moment integrals for every time-frequency bin.  This extends the
framework of Marsat \& Baker~\cite{Marsat2018}, who studied the time-frequency LISA
response purely in frequency domain, and complements the independent
work of Bandopadhyay, Chapman-Bird \& Vecchio~\cite{Bandopadhyay2025}, who employ a
Fresnel-kernel representation for global coherent SBHB searches in LISA and use the leading-order frequency-domain LISA response
of~\cite{Marsat2018} for every time tranche. We also note the attempt to apply the time-domain Fresnel kernel
formalism to LVK binary neutron stars early detection~\cite{Tenorio2025}. A time-frequency-domain LISA response using WDM transforms
has been recently designed in~\cite{Kinowski2026,Moore2026}, which complements the present work that is entirely based on STFT transforms;
more generally, work using the WDM transform has recently become active in gravitational-wave astronomy~\cite{Vajpeyi2026,Pearson2026,Cornish2026a,Cornish2026b,Johnson2026b}.

The formalism translates directly into an efficient Time-Delay Interferometry (TDI)
construction.  Because the dominant effect of the light-travel-time delays is a phase
factor, the TDI combination reduces to a
linear matrix operation on the time-frequency grid.  The entire pipeline, from
frequency-domain waveform to time-frequency TDI, is implemented in the open-source packages
\texttt{tfwaves} (Python) and \texttt{jaxtfwaves} (JAX), enabling fast ensemble Markov Chain Monte Carlo (MCMC)
inference. The sibling formalism that computes the transformation from time-domain waveform to time-frequency TDI is
described in a companion paper~\cite{Ghosh2026}.

We validate the approach on the six Mojito Light SBHB sources~\cite{babak_lisa_2026},
first to assess the validity of the formalism, and then
demonstrating accurate reproduction of the catalogue
signal and successful recovery of source parameters.  Full Bayesian parameter estimation
with the
\texttt{jexplore}~\cite{jexplore} ensemble sampler recovers the source parameters,
including chirp mass and sky position.  The paper is organized as follows.
The demonstration dataset is shortly described in Section~\ref{sec:data}.
Section~\ref{sec:tf} develops the analytic STFT approximation and its error indicators.
Section~\ref{sec:lisa} applies the formalism to the LISA single-link response and the
approximate TDI construction.  Section~\ref{sec:accuracy} presents the Bayesian framework and
then parameter estimation of the chosen sources. Conclusions are given in Section~\ref{sec:conclusion}.

\begin{figure*}
    \centering
    \includegraphics[width=.48\textwidth]{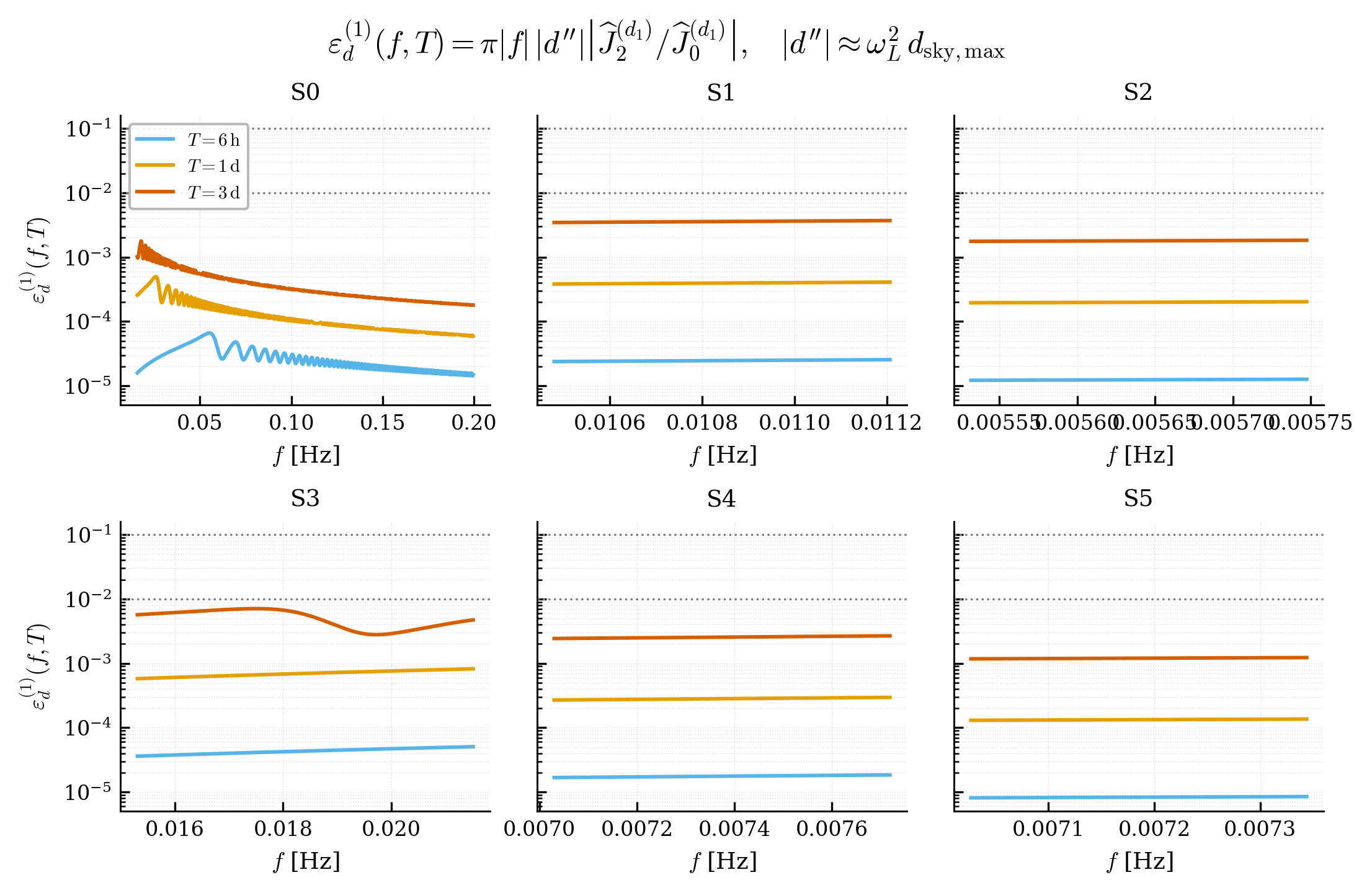}
    \hfill
    \includegraphics[width=.48\textwidth]{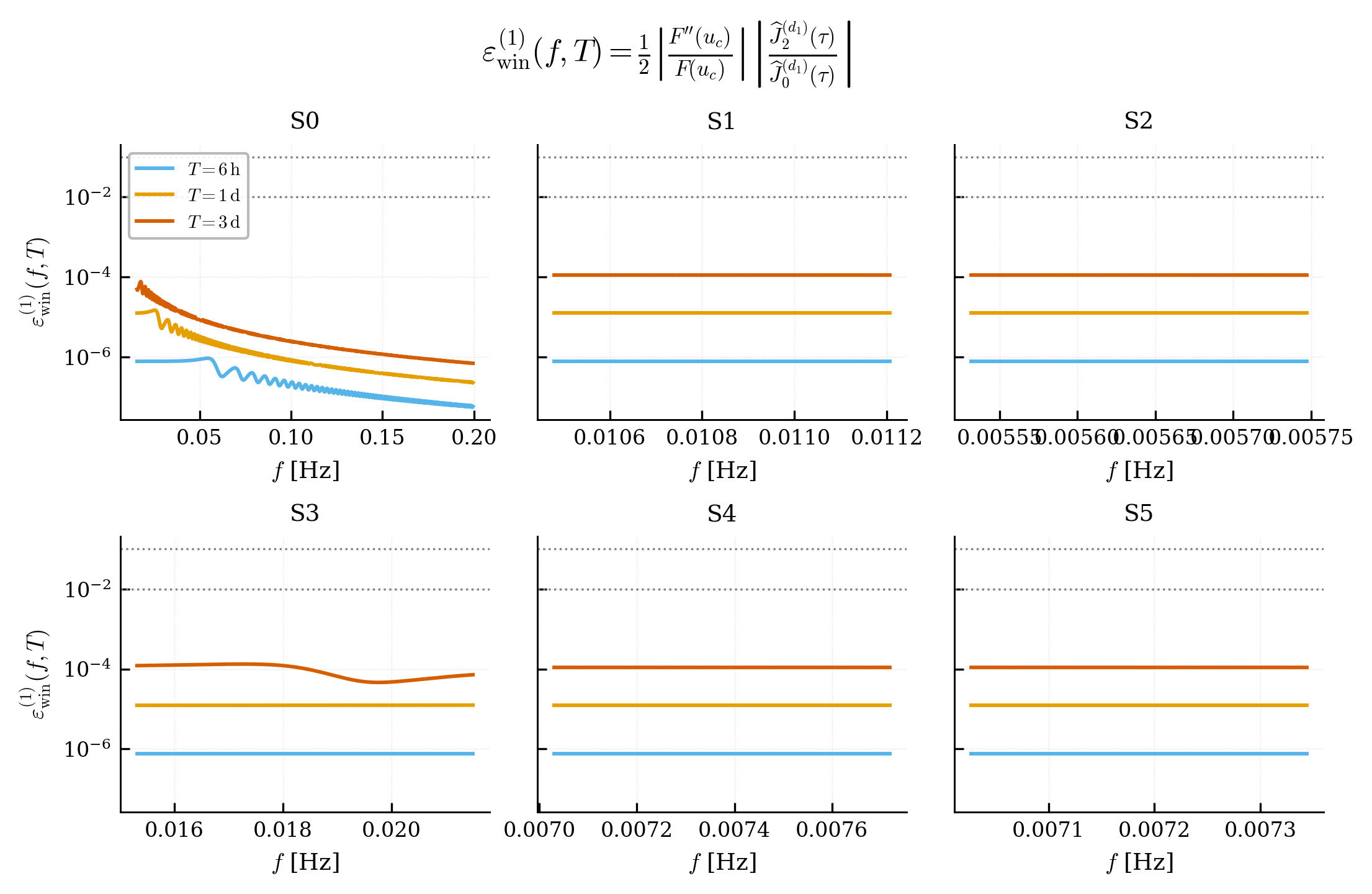}
    \caption{%
    Window-size dependence of the two Fresnel-weighted error indicators for each of the
    six Mojito Light sources (one panel per source).
    The three curves correspond to $T=6\,\mathrm{h}$ (blue), $1\,\mathrm{d}$ (orange),
    and $3\,\mathrm{d}$ (red).
    Horizontal dotted lines mark the $1\%$ and $10\%$ thresholds.
    \textit{Left:} the delay Fresnel-weighted estimate
    $\epsilon_d^{(1)}(f,T) = \pi|f|\,|d''(u_c)|\,|\widehat{J}_2^{(d_1)}/\widehat{J}_0^{(d_1)}|$
    (Eq.~\eqref{eq:eps_d1}), the dominant error indicator.
    Source~0, spanning the widest band ($0.015$--$0.2\,\mathrm{Hz}$), shows the
    largest variation with frequency.
    \textit{Right:} the modulation Fresnel-weighted estimate
    $\epsilon_{\mathrm{win}}^{(1)}(f,T)=\tfrac{1}{2}|F''(u_c)/F(u_c)|\,|\widehat{J}_2^{(d_1)}/\widehat{J}_0^{(d_1)}|$
    (Eq.~\eqref{eq:eps_win1}).
    Even at $T=3\,\mathrm{d}$ both indicators stay below $10^{-2}$ for all sources.}
    \label{fig:window_scan_eps}
\end{figure*}

\begin{figure*}
    \centering
    \includegraphics[width=.8\textwidth]{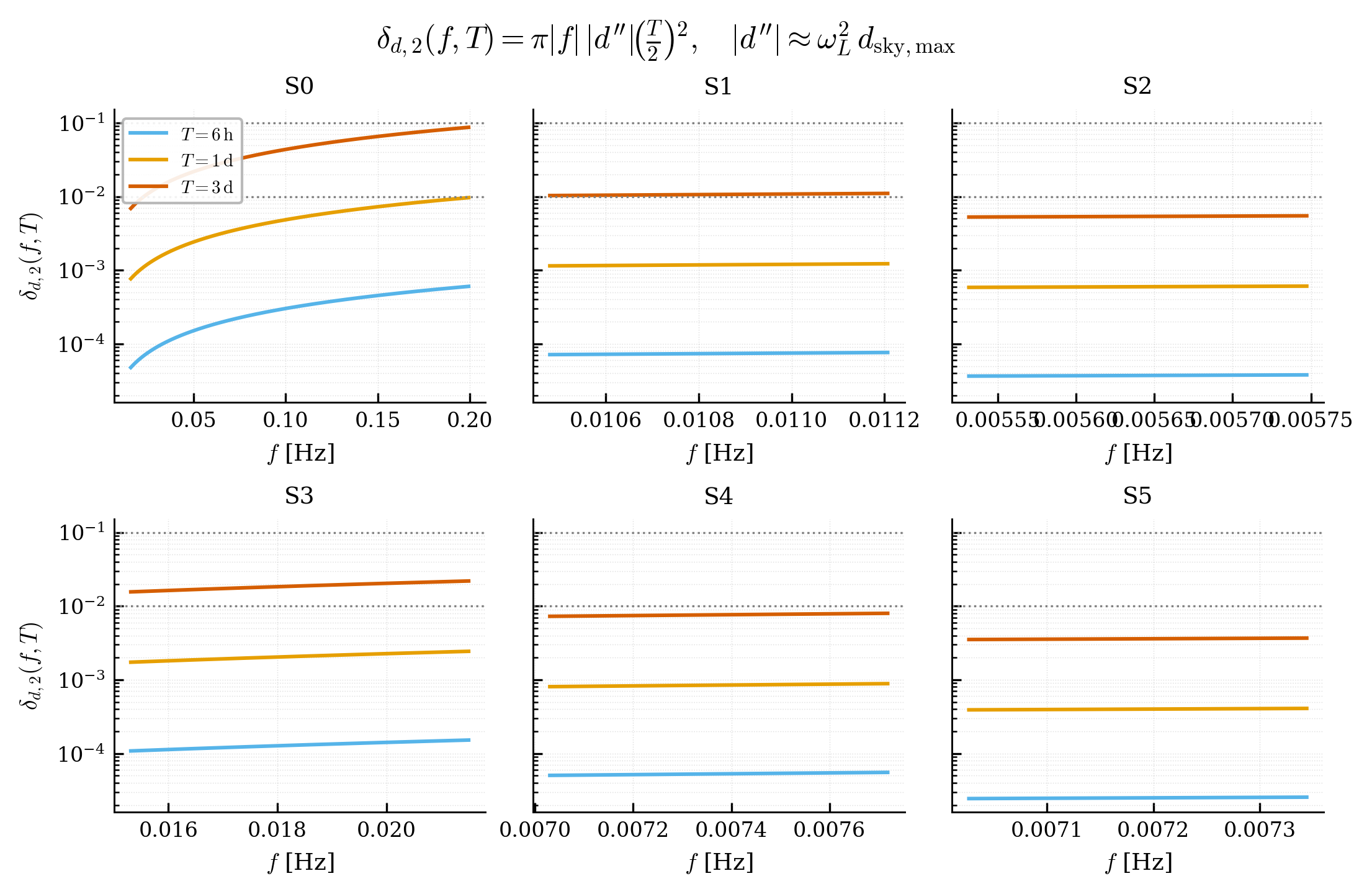}
    \caption{%
    Window-size dependence of the window-weighted error indicator $\delta_{d,2}(f,T) = \pi|f|\,|d''(u_c)|\,\left(\frac{T}{2}\right)^2$ for each of the
    six Mojito Light sources (one panel per source).
    The three curves correspond to $T=6\,\mathrm{h}$ (blue), $1\,\mathrm{d}$ (orange),
    and $3\,\mathrm{d}$ (red).
    Horizontal dotted lines mark the $1\%$ and $10\%$ thresholds.
    The delay Fresnel-weighted estimate
    $\epsilon_d^{(1)}(f,T) = \pi|f|\,|d''(u_c)|\,|\widehat{J}_2^{(d_1)}/\widehat{J}_0^{(d_1)}|$
    (Eq.~\eqref{eq:delta_d2}), the dominant error indicator.
    Curves rise with $f$ (since $\delta^{(1)}\propto|f|$) and scale as $T^2$.
    At $T=1\,\mathrm{d}$ both indicators stay below $10^{-2}$ for all sources;
    at $T=3\,\mathrm{d}$, $\epsilon_d^{(1)}$ can approach $\sim\!10^{-1}$ for Source~0.
    Since $|F''/F|\approx\omega_L^2$, $\delta_{\Phi,2}$ is not shown as all curves are flat and remain well below $10^{-2}$.}
    \label{fig:window_scan_delta}
\end{figure*}

\section{Data}
\label{sec:data}
All results involving SBHB sources will make use of the so-called Mojito-Lite dataset, the first official common mock dataset of CNES' Distributed Data Processing Center: 730.5 days of data sampled every 2.5s, provided as time series of the XYZ and AET TDI
channels~\cite{prince2002,tinto2021,Tinto1999, Armstrong1999, Estabrook2000}.
The Mojito Light dataset is designed as a collection of bricks that the user is free to linearly combine to build the dataset on which they want to train.
In particular, it contains of six bricks, labeled from 0 to 5, that describe an early inspiral SBHB that live in the $\mathrm{mHz}$ band, where they will be seen by LISA.
Those six SBHB have been selected using the phenomenological model of~\cite{babak_stochastic_2023}, which has been calibrated on the results of the LVK third observing run.
The distance of Source~1 has been tweaked by hand to ensure a high enough SNR, providing an easier setup to test methods in a favorable regime. More details on the 
source selection process is given in~\cite{babak_lisa_2026}.
We recapitulate the parameters of the six sources in Table~\ref{tab:cat_params}, along with their labels. The dataset also contains a noise brick that has both a time-domain
realisation of instrumental noise and a set of log-sampled one-sided noise cross spectral densities that we use to compute inner products in the Bayesian analysis context.

\section{Time-Frequency Representation from Frequency-Domain Waveforms}
\label{sec:tf}

\subsection{Problem setup and notation}

We assume throughout that the gravitational-wave model is provided in frequency domain in amplitude-phase form,
\begin{equation}
    \tilde{h}(f)=A(f)e^{-i\Phi(f)},
\end{equation}
where $A$ and $\Phi$ are the real valued amplitude and phase of the waveform, with Fourier convention
\begin{equation}
    \tilde{h}(f)=\Fcal\{h\}(f)
    \triangleq \int_{-\infty}^{+\infty} h(t)e^{-2i\pi ft}\,\dd t,
\end{equation}
and inverse transform
\begin{equation}
    h(t)=\Fcal^{-1}\{\tilde{h}\}(t)
    \triangleq \int_{-\infty}^{+\infty} \tilde{h}(f)e^{2i\pi ft}\,\dd f.
\end{equation}
The Short Time Fourier Transform (STFT) of a time-domain signal $h$ is defined by
\begin{equation}
    \mathcal{H}(\tau,f) \triangleq
    \int_{-\infty}^{+\infty}
    w(t-\tau)h(t)e^{-2i\pi ft}\,\dd t,
    \label{eq:stft_def}
\end{equation}
where $w$ is a real, even window normalized to unit area,
\begin{equation}
    \int_{-\infty}^{+\infty} w(t)\,\dd t = 1.
\end{equation}
We will also use $\STFT\left\{t\mapsto h(t)\right\}(\tau,f) = \mathcal{H}(\tau, f)$ as an alternative notation.
The purpose of this section is to derive an analytic approximation to $\mathcal{H}(\tau,f)$ directly from $A(f)$ and $\Phi(f)$, without first building a full time-domain waveform
and then recomputing its STFT numerically. This is advantageous when the underlying waveform model is intrinsically frequency-domain.

\subsection{Local STFT approximation}

Inserting the inverse Fourier transform into Eq.~\eqref{eq:stft_def} gives
\begin{equation}
    \mathcal{H}(\tau,f)=
    \iint_{\R^2}
    w(t-\tau)\tilde{h}(\nu)e^{2i\pi(\nu-f)t}\,\dd \nu\,\dd t.
\end{equation}
To extract an explicit formula, we adopt a local approximation around the analysis frequency $f$: we treat the amplitude as approximately constant over the frequency interval effectively probed by one STFT bin and expand the phase to quadratic order, capturing the leading frequency-curvature effects. Keeping the amplitude at leading order and the phase to quadratic order yields
\begin{align}
    A(\nu) &\approx A(f), \\
    \Phi(\nu) &\approx \Phi(f)
    + 2\pi t_f(f)(\nu-f)
    + \pi t_f'(f)(\nu-f)^2,
\end{align}
where we introduced the time-of-frequency function
\begin{equation}
    t_f(f) \triangleq \frac{1}{2\pi}\frac{\dd \Phi}{\dd f}(f).
    \label{eq:tf_def}
\end{equation}
Physically, $t_f$ identifies the arrival time of the frequency component $f$, while $t_f'$ contains the chirping rate information. The associated timescale
\begin{equation}
    T_f(f) \triangleq \sqrt{\frac{|t_f'(f)|}{2\pi}}
    \label{eq:Tf_def}
\end{equation}
measures the chirping rate timescale and serves as the natural reference against which the window duration $T$ is compared throughout the paper (see also Sec.~\ref{sec:timescale_check})~\cite{Marsat2018}.

After standard manipulations, the STFT becomes
\begin{equation}
    \mathcal{H}(\tau,f) \approx A(f)e^{-i\Phi(f)}\,\Kf(\tau),
    \label{eq:stft_local}
\end{equation}
where we define the \emph{windowed Fresnel kernel}
\begin{equation}
    \Kf(\tau)
    \triangleq
    \left[
        w * \Fcal^{-1}
        \left\{\nu \mapsto e^{-i\pi t_f'(f)\nu^2}\right\}
    \right]
    \bigl(\tau-t_f(f)\bigr).
    \label{eq:Kf_def}
\end{equation}
The time-frequency representation is therefore controlled by $\Kf$, a Fresnel-like kernel whose width depends on $t_f'(f)$. This interpretation is important conceptually: at fixed analysis frequency, the STFT is concentrated around the time $t_f(f)$ and broadened by the local curvature of the Fourier phase. Strongly curved phases produce wider kernels, while nearly linear phases are more sharply localized in time. The local approximation is therefore governed by a competition between the signal's intrinsic phase-curvature scale and the width imposed by the analysis window.

The inverse transform of the quadratic phase factor is analytic:
\begin{equation}
    \begin{split}
        \Fcal^{-1}\!&
        \left\{
            e^{-i\pi t_f'(f)\nu^2}
        \right\}(t)
        = \frac{1}{\sqrt{|t_f'(f)|}} \\
        &\quad \times \exp\left[
              i\pi\frac{t^2}{t_f'(f)}
              - i\,\sgn\bigl(t_f'(f)\bigr)\frac{\pi}{4}
          \right].
    \end{split}
\end{equation}
For a rectangular window of duration $T$,
\begin{equation}
    w(t)=
    \begin{cases}
        1/T, & t\in[-T/2,T/2], \\
        0, & \text{otherwise},
    \end{cases}
\end{equation}
Eq.~\eqref{eq:stft_local} holds with the kernel given explicitly by
\begin{equation}
    \begin{split}
        \Kf(\tau)
        ={}&
        \frac{e^{-i\,\sgn(t_f'(f))\pi/4}}{T\sqrt{|t_f'(f)|}}\\
        &\times\int_{\tau-T/2}^{\tau+T/2}
            \exp\!\left[
                i\pi\frac{(u-t_f(f))^2}{t_f'(f)}
            \right]\dd u.
    \end{split}
    \label{eq:stft_rectangular}
\end{equation}

Equation~\eqref{eq:stft_rectangular} is the basic kernel used below. The unit-area rectangular window is adopted for algebraic simplicity: it gives compact Fresnel-type expressions and
makes the detector-response treatment explicit. For the purpose of validation, we refer to the \emph{STFT envelope} as the magnitude profile $|\mathcal{H}(\tau,f)|$ at fixed analysis frequency,
plotted against the shifted time coordinate $\delta\tau\triangleq \tau-t_f(f)$ and normalized by its maximum over $\tau$.

\begin{figure*}
    \centering
    \includegraphics[width=.8\textwidth]{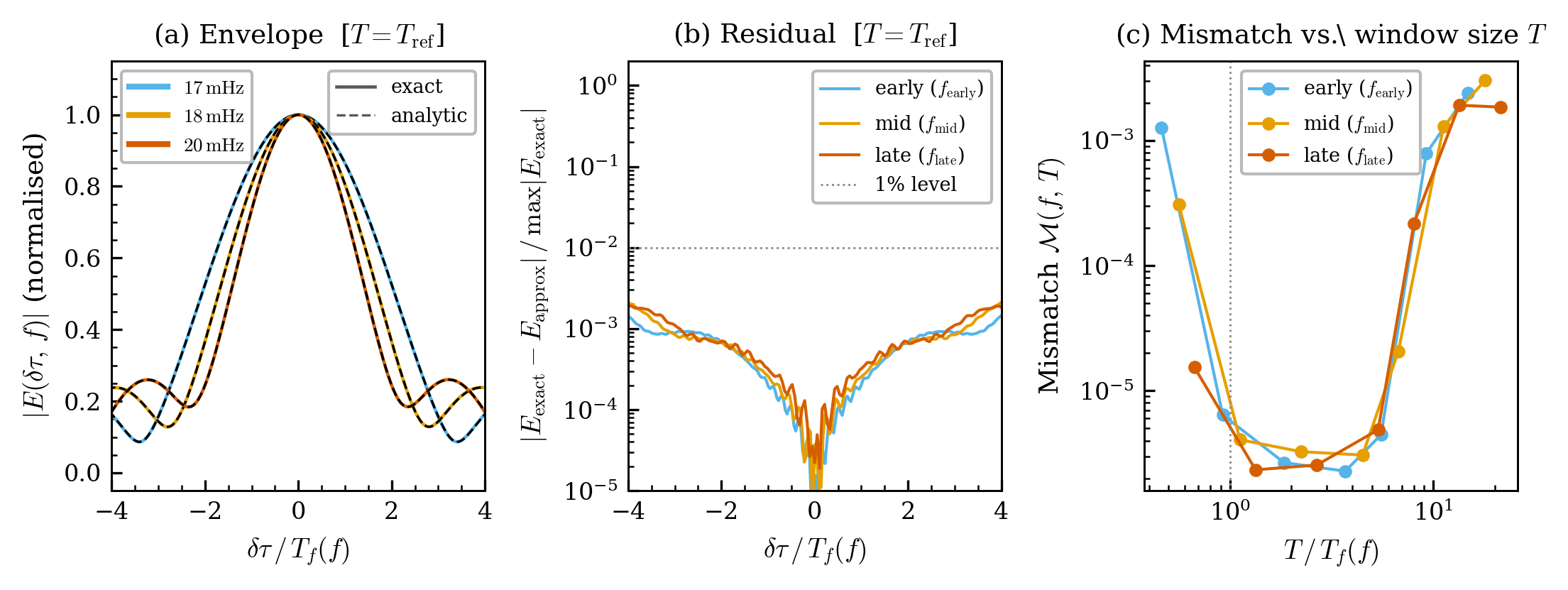}
    \caption{Local validation of the quadratic-phase STFT approximation for Source~3. Panel~(a) compares the normalized STFT-envelope magnitudes of the numerical STFT and of the analytic approximation at $T=T_\mathrm{ref}=1\,\mathrm{d}$ for three representative frequencies ($\approx 17$, $18$, and $20\,\mathrm{mHz}$). Panel~(b) shows the pointwise residual between those two local constructions, normalized by the peak of the numerical STFT envelope. Panel~(c) shows the corresponding local mismatch as a function of the dimensionless window size $T/T_f(f)$ for the same three frequencies.}
    \label{fig:tf_local_validation}
\end{figure*}

\begin{figure}
    \centering
    \includegraphics[width=\columnwidth]{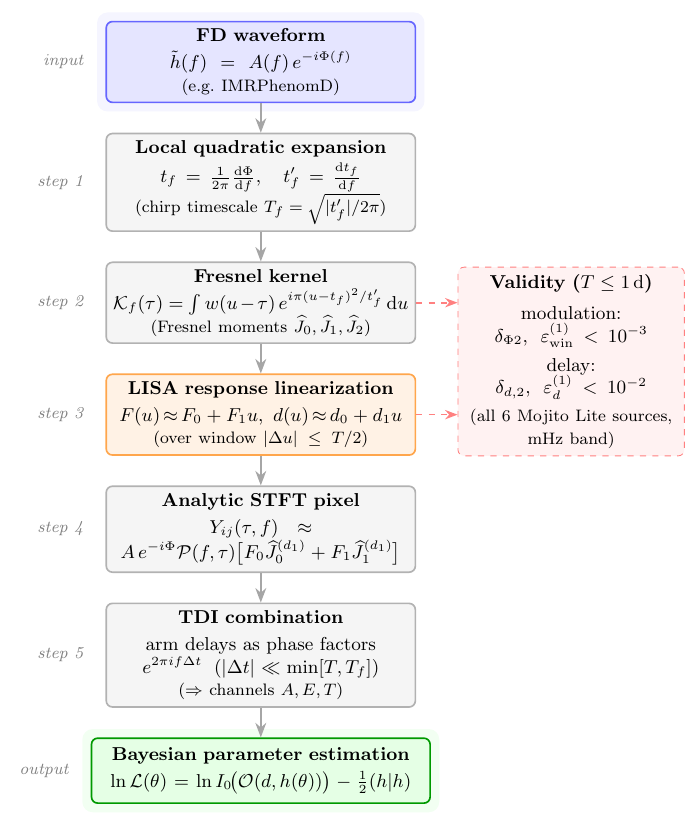}
    \caption{Pipeline for computing the analytic STFT approximation of the LISA
    response from a frequency-domain waveform $\tilde{h}(f)=A(f)e^{-i\Phi(f)}$.
    Starting from the FD waveform, a local quadratic expansion of the phase yields
    the time-of-frequency $t_f$ and its derivative $t_f'$, which determine the
    Fresnel kernel $\mathcal{K}_f(\tau)$ (Sec.~\ref{sec:tf}).  Linearizing the
    LISA antenna-pattern modulation $F$ and sky-projection delay $d$ over each
    STFT window (Sec.~\ref{sec:lisa}) produces the analytic TF response $Y(\tau,f)$
    in closed form.  The dashed red box lists the four error indicators
    (Eqs.~\eqref{eq:delta_Phi2}--\eqref{eq:eps_d1}) whose smallness guarantees
    validity of the approximation.}
    \label{fig:workflow}
\end{figure}

\subsection{Modulated and delayed signals}

The LISA single-link response involves both amplitude modulation from the antenna pattern and time delay from light-travel geometry. Both effects can be encoded in a term of the form
\begin{equation}
    y(t)=F(t)h\bigl(t+d(t)\bigr),
\end{equation}
where $F$ is a slowly varying modulation and $d$ is a slowly varying delay. Extending the windowed Fresnel kernel's definition to functions $g$ by writing
\begin{align}
    \Kf& [g](\tau)
    \triangleq 
    \frac{e^{-i\,\sgn(t_f'(f))\pi/4}}{\sqrt{|t_f'(f)|}} \nonumber\\
    & \times\int_{-\infty}^{+\infty}
        g(u)\,w(u-\tau)
        \exp\!\left[
            i\pi\frac{(u-t_f(f))^2}{t_f'(f)}
        \right]\dd u,
    \label{eq:Kf_transform}
\end{align}
so that $\Kf(\tau)=\Kf[1](\tau)$ recovers Eq.~\eqref{eq:Kf_def}, the local quadratic-phase approximation gives
\begin{equation}
    Y(\tau,f) \approx A(f)e^{-i\Phi(f)}\,\Kf[G_f](\tau),
    \label{eq:stft_mod_delayed}
\end{equation}
where
\begin{equation}
    G_f(u) = F(u)e^{2i\pi f d(u)}.
    \label{eq:G_def}
\end{equation}
The sign in Eq.~\eqref{eq:G_def} follows directly from the Fourier convention adopted in this paper. Because $d(u)$ is itself negative for a retarded LISA response,
this remains physically consistent with the usual geometric interpretation.

For a rectangular window, Eq.~\eqref{eq:Kf_transform} specializes to
\begin{align}
    \Kf&[g](\tau)
    =
    \frac{e^{-i\,\sgn(t_f'(f))\pi/4}}{T\sqrt{|t_f'(f)|}} \nonumber\\
    & \times\int_{\tau-T/2}^{\tau+T/2}
        g(u)
        \exp\!\left[
            i\pi\frac{(u-t_f(f))^2}{t_f'(f)}
        \right]\dd u,
    \label{eq:stft_mod_rect}
\end{align}
and in particular $\Kf(\tau)=\Kf[1](\tau)$ coincides with Eq.~\eqref{eq:stft_rectangular}.

\begin{figure*}
    \centering
    \includegraphics[width=.8\textwidth]{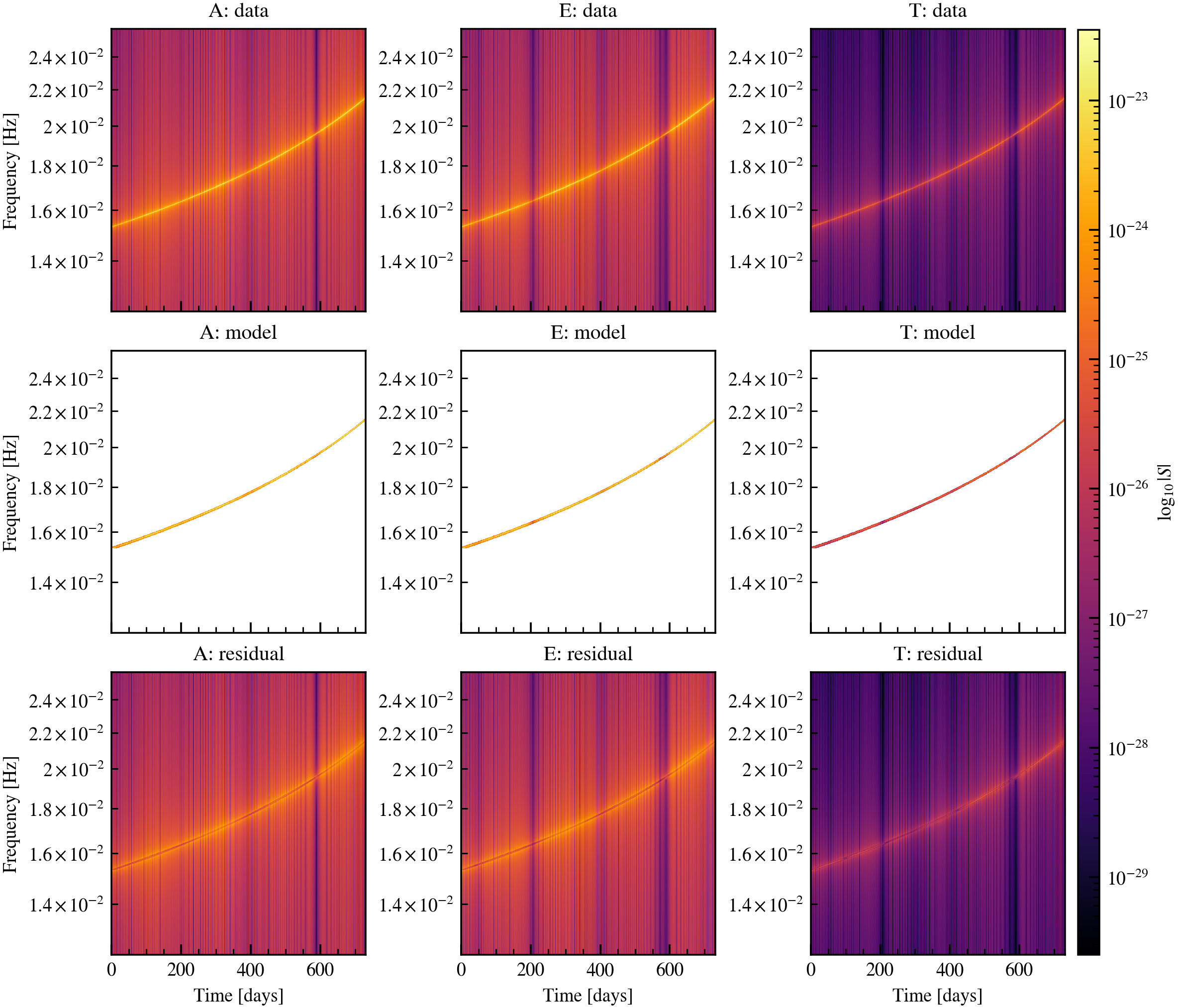}
    \caption{Heatmap comparison of data in the time-frequency space for Mojito Light source 3.}
    \label{fig:heatmap_tf_plane}
\end{figure*}

To obtain a closed form that is rather inexpensive to evaluate, we interpolate $F$ and $d$ linearly over each time bin,
\begin{align}
    F(u) &\approx F_0 + F_1 u, \\
    d(u) &\approx d_0 + d_1 u,
\end{align}
with coefficients determined from the values of $F$ and $d$ at the edges of the interval $[\tau-T/2,\tau+T/2]$. Introducing the shifted kernel center
\begin{equation}
    u_c \triangleq t_f + t_f'd_1,
\end{equation}
and re-centering the already linear amplitude ansatz as
\begin{equation}
    F_0 + F_1u = A_0 + A_1(u-u_c),
\end{equation}
with
\begin{equation}
    A_0 = F_0 + F_1u_c,
    \qquad
    A_1 = F_1,
\end{equation}
and finally defining the shifted centered Fresnel moments
\begin{equation}
    \widehat J_n^{(d_1)}(\tau)
    \triangleq
    \int_{\tau-T/2}^{\tau+T/2}
    (u-u_c)^n
    \exp\left[i\pi\frac{(u-u_c)^2}{t_f'}\right]\dd u,
    \label{eq:shifted_centered_moments}
\end{equation}
where the superscript $d_1$ labels the shift of the kernel center through $u_c$, the Fresnel integral entering $\Kf[G_f]$ in Eq.~\eqref{eq:stft_mod_rect} satisfies
\begin{equation}
    \begin{split}
        \int_{\tau-T/2}^{\tau+T/2}
            G_f(u)
            e^{i\pi(u-t_f)^2/t_f'}\dd u
        &\approx \\
        &\hspace{-7em}\mathcal{P}(f,\tau)\left[
            A_0\widehat J_0^{(d_1)}(\tau)
            + A_1\widehat J_1^{(d_1)}(\tau)
        \right],
    \end{split}
    \label{eq:Jkernel_main}
\end{equation}
where, for compactness, we have suppressed the explicit $f$ dependence of $t_f$ and $t_f'$, and
\begin{align}
    \mathcal{P}(f,\tau)
    &= \exp\left[
        2i\pi f d_0
        + i\pi\left(2t_fd_1 - t_f'd_1^2\right)
    \right],
\end{align}
\begin{align}
    \widehat J_1^{(d_1)}(\tau)
    &= \frac{t_f'}{2i\pi}
         \Biggl[
           e^{i\pi(\tau+T/2-u_c)^2/t_f'} \nonumber\\
    &\hspace{5.8em}
           - e^{i\pi(\tau-T/2-u_c)^2/t_f'}
         \Biggr].
    \label{eq:J1_shifted_final}
\end{align}

\subsection{Approximation hierarchy and validity regime}
\label{sec:timescale_check}

The approximation of Eq.~\eqref{eq:Jkernel_main} rests on two independent conditions.
First, the Fourier phase must be well described by a quadratic expansion within one frequency bin (governed by the chirp timescale $T_f$).
Second, the modulation $F$ and delay $d$ must be nearly linear across one time window (governed by the window duration $T$).
This section quantifies both conditions through four dimensionless error indicators derived directly from the waveform.

For all six Mojito Light sources, we have verified that the intrinsic,
$T$-independent indicators of Marsat and Baker (their Eqs.~(52a)--(52d))~\cite{Marsat2018} remain
well below $10^{-2}$ across the signal band. The window-specific bounds
derived below are more directly tied to the STFT kernel of
Eq.~\eqref{eq:stft_mod_rect} and control the accuracy for any chosen $T$.
The total error in Eq.~\eqref{eq:Jkernel_main} splits cleanly into a modulation contribution and a delay contribution; we bound each in turn.

\begin{figure*}[htbp]
    \centering
    \includegraphics[width=\textwidth]{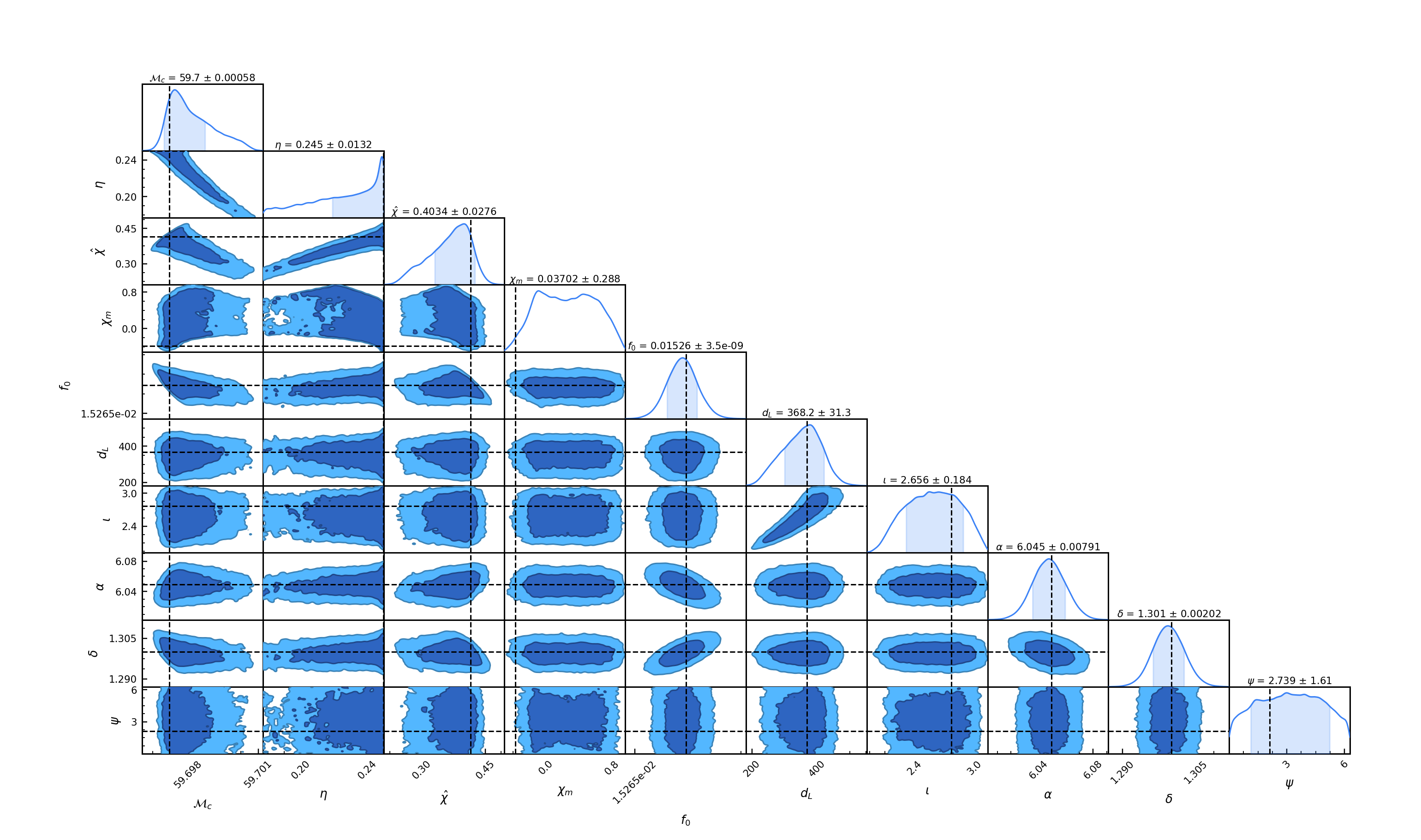}
    \caption{%
    Corner plot of the posterior distribution for Source~0 (noiseless data run).
    Shown are the one- and two-dimensional marginals for the intrinsic parameters
    ($\mathcal{M}_c$, $\eta$, $\hat{\chi}$, $\chi_m$) and selected extrinsic parameters
    ($d_L$, $\iota$, $\alpha$, $\delta$).
    Contours enclose the 68\% and 95\% credible regions.
    Vertical and horizontal lines mark the injected parameter values.}
    \label{fig:corner_source0}
\end{figure*}

\textit{Modulation error.}---We first bound the error from treating $F$ as linear.
After factoring out $\mathcal{P}(f,\tau)$, which captures the linearized delay,
we write $F$ as its linear interpolant plus the interpolation remainder:
\begin{equation}
    F(u) = \bigl[A_0 + A_1(u-u_c)\bigr] + R(u),
\end{equation}
where $R(u) \triangleq F(u) - A_0 - A_1(u-u_c)$ is exact by definition.
Substituting into Eq.~\eqref{eq:stft_mod_rect} and using the moments~\eqref{eq:shifted_centered_moments},
\begin{multline}
        \int_{\tau-T/2}^{\tau+T/2}
            G_f(u)
            \exp\!\left[i\pi\frac{(u-t_f)^2}{t_f'}\right]\dd u
        \\
        = \mathcal P(f,\tau)
           \Bigl[
              A_0\widehat J_0^{(d_1)}(\tau)
              + A_1\widehat J_1^{(d_1)}(\tau)
              + \mathcal{R}(\tau)
           \Bigr],
    \label{eq:fresnel_moment_expansion}
\end{multline}
where $\mathcal{R}(\tau)\triangleq\int_{\tau-T/2}^{\tau+T/2}R(u)\exp[i\pi(u-u_c)^2/t_f']\,\dd u$
is the Fresnel-weighted remainder. The first two terms reproduce Eq.~\eqref{eq:Jkernel_main}
exactly; the approximation error is entirely contained in $\mathcal{R}(\tau)$.

To bound $\mathcal{R}(\tau)$ we apply the Lagrange remainder formula to the
linear interpolant through the window edges $u=\tau\pm T/2$:
\begin{align}
    R(u) &= \tfrac{1}{2}F''(\xi_u)\,
           (u - \tau + T/2)(u - \tau - T/2), \\
    & \mbox{where } \xi_u \in [\tau-T/2,\,\tau+T/2].\nonumber
    \label{eq:Lagrange_F}
\end{align}
The product $(u-\tau+T/2)(u-\tau-T/2)$ vanishes at both window edges and
attains its maximum magnitude $(T/2)^2$ at the midpoint $u=\tau$.
Replacing $F''(\xi_u)$ by $F''(u_c)$ and integrating against the Fresnel weight,
we obtain $|\mathcal{R}(\tau)|\lesssim\tfrac{1}{2}|F''(u_c)|(T/2)^2|\widehat{J}_0^{(d_1)}(\tau)|$,
which gives the conservative relative error bound
\begin{equation}
    \delta_{\Phi,2}(f,T)
    \triangleq \frac{1}{2}\!\left(\frac{T}{2}\right)^{\!2}
    \left|\frac{F''}{F}\right|_{u=u_c}
    \approx \frac{1}{2}\!\left(\frac{T}{2}\right)^{\!2}\omega_L^2,
    \label{eq:delta_Phi2}
\end{equation}
where $\omega_L = 2\pi/T_\mathrm{year}$ and $|F''/F|\approx\omega_L^2$ from the annual
modulation of the LISA constellation. (Since $F$ does not depend on $f$, the
mixed delay-frequency coupling is entirely absorbed into $\mathcal{P}(f,\tau)$
and contributes no separate error term.)

The bound $\delta_{\Phi,2}$ uses the worst-case Lagrange maximum $(T/2)^2$.
A tighter estimate replaces this by the actual Fresnel-weighted mean-square
displacement $|\widehat J_2^{(d_1)}/\widehat J_0^{(d_1)}|$:
\begin{equation}
    \epsilon_{\mathrm{win}}^{(1)}(f,\tau,T)
    \triangleq
    \frac{1}{2}
    \left|\frac{F''(u_c)}{F(u_c)}\right|
    \left|\frac{\widehat J_2^{(d_1)}(\tau)}{\widehat J_0^{(d_1)}(\tau)}\right|.
    \label{eq:eps_win1}
\end{equation}

\begin{figure*}[htbp]
    \centering
    \includegraphics[width=\textwidth]{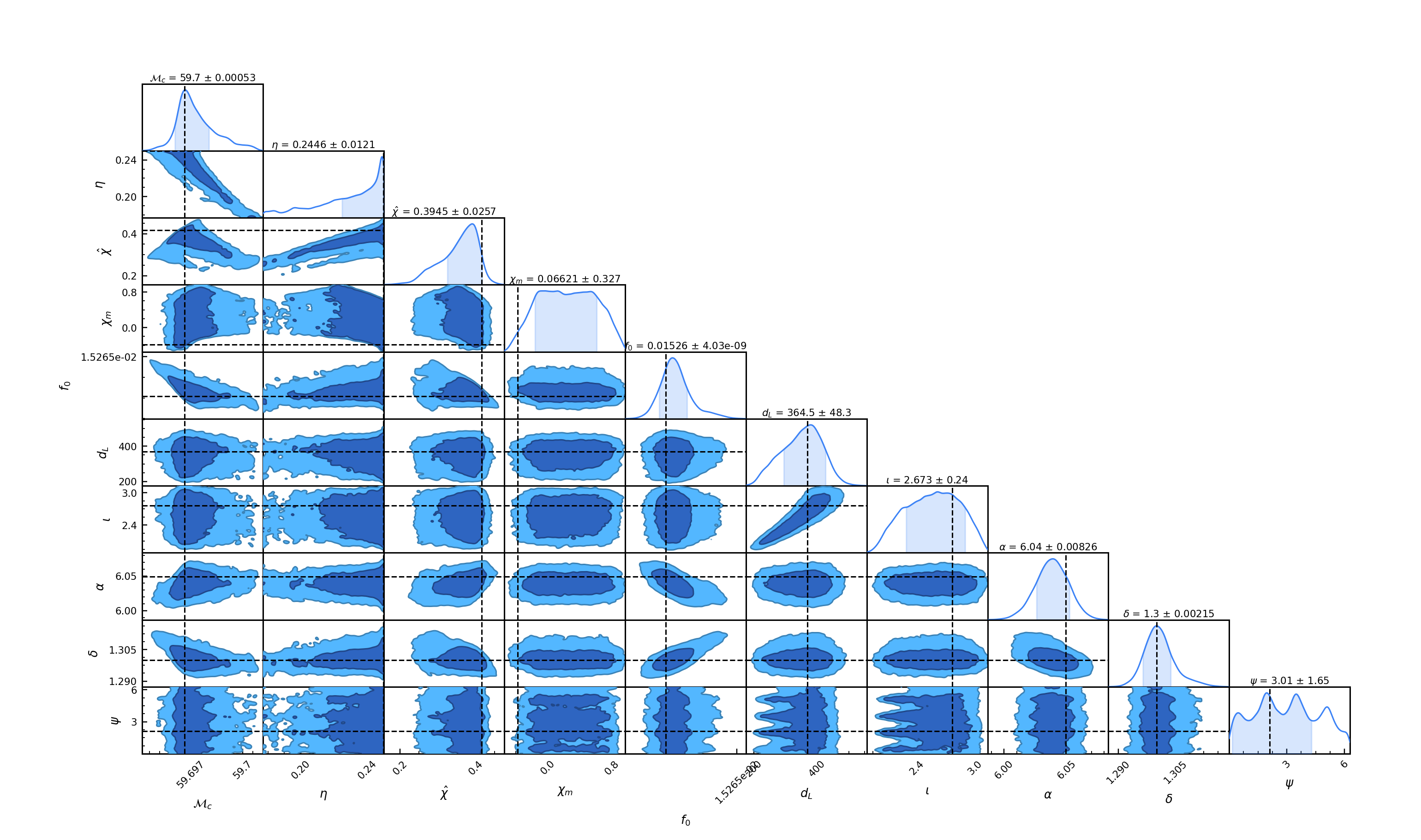}
    \caption{%
    Corner plot of the posterior distribution for Source~0 (noisy data run).
    Shown are the one- and two-dimensional marginals for the intrinsic parameters
    ($\mathcal{M}_c$, $\eta$, $\hat{\chi}$, $\chi_m$) and selected extrinsic parameters
    ($d_L$, $\iota$, $\alpha$, $\delta$).
    Contours enclose the 68\% and 95\% credible regions.
    Vertical and horizontal lines mark the injected parameter values.}
    \label{fig:corner_source0_noisy}
\end{figure*}

\textit{Delay error.}---The same Lagrange argument bounds the error from treating
$d$ as linear. The quadratic remainder $R_d(u)\triangleq d(u)-d_0-d_1 u$
vanishes at both window edges $u=\tau\pm T/2$ and satisfies
$|R_d(u)|\le\tfrac{1}{2}|d''(u_c)|(T/2)^2$.

Unlike $F$, however, the delay enters $G_f(u)=F(u)e^{2\pi ifd(u)}$ through a
complex exponential: writing $d(u)=d_0+d_1 u+R_d(u)$, the approximation retains
only $e^{2\pi if(d_0+d_1 u)}$, so the pointwise relative error in the integrand
is $|e^{2\pi ifR_d(u)}-1|\le|2\pi fR_d(u)|$, where $|e^{i\theta}-1|\le|\theta|$
holds exactly for all real $\theta$. Applying the Lagrange bound on $|R_d|$ and
the Fresnel-moment substitution as above then yields the pair
\begin{align}
    \delta_{d,2}(f,T) &\triangleq \pi|f|\,|d''(u_c)|\!\left(\frac{T}{2}\right)^{\!2},
    \label{eq:delta_d2}\\
    \epsilon_d^{(1)}(f,\tau,T) &\triangleq \pi|f|\,|d''(u_c)|
        \left|\frac{\widehat J_2^{(d_1)}(\tau)}{\widehat J_0^{(d_1)}(\tau)}\right|,
    \label{eq:eps_d1}
\end{align}
bounding the relative STFT error from the delay linearization.
Note that no $d(u_c)$ appears in the denominator: unlike $F$, whose relative
curvature $|F''/F|$ sets the modulation bound, the delay phase factor has unit
magnitude, so the normalizing reference is $|e^{2\pi ifd(u_c)}|=1$.

For LISA, the dominant time-varying delay is the SSB sky-projection term
$d_{\mathrm{sky}}(t)=-\hat{k}\cdot\hat{x}(t)/c$, with amplitude
$|d_{\mathrm{sky,max}}|\le R_\odot/c\approx499\,|\!\cos\beta|\,\mathrm{s}$
where $\beta$ is the ecliptic latitude of the source.
Its second derivative satisfies $|d''|\approx\omega_L^2|d_{\mathrm{sky,max}}|$,
the same orbital frequency factor that governs $|F''/F|$.
As a result, both delay indicators scale simply with their modulation counterparts:
\begin{equation}
    \frac{\delta_{d,2}}{\delta_{\Phi,2}}
    = \frac{\epsilon_d^{(1)}}{\epsilon_{\mathrm{win}}^{(1)}}
    = 2\pi|f|\,|d_{\mathrm{sky,max}}|.
    \label{eq:delay_ratio}
\end{equation}
For the Mojito Light sources it ranges from $\mathcal{O}(10)$ to $\mathcal{O}(50)$
across the mHz band, making the delay linearization the dominant source of
approximation error.

\begin{figure*}[htbp]
    \centering
    \includegraphics[width=\textwidth]{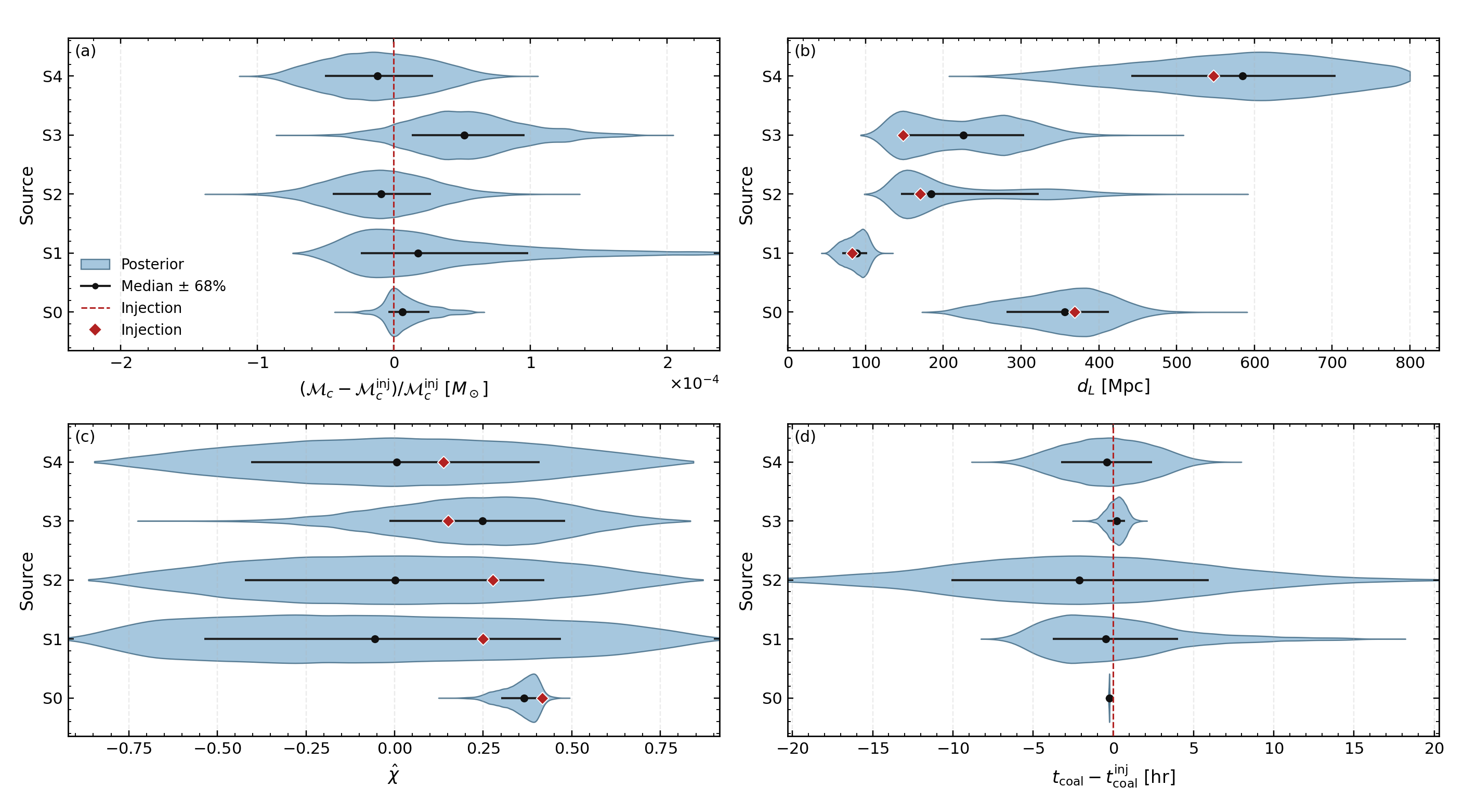}
    \caption{%
    One-dimensional posterior summaries for selected parameters across Mojito Light sources 0 to 4: chirp mass, luminosity distance, first spin parameter $\hat{\chi}$ and time of coalescence.
    The red diamonds and vertical dashed lines show the injections. Source 5 is displayed on a separate figure.}
    \label{fig:violin_sources}
\end{figure*}

\begin{figure*}[htbp]
    \centering
    \includegraphics[width=\textwidth]{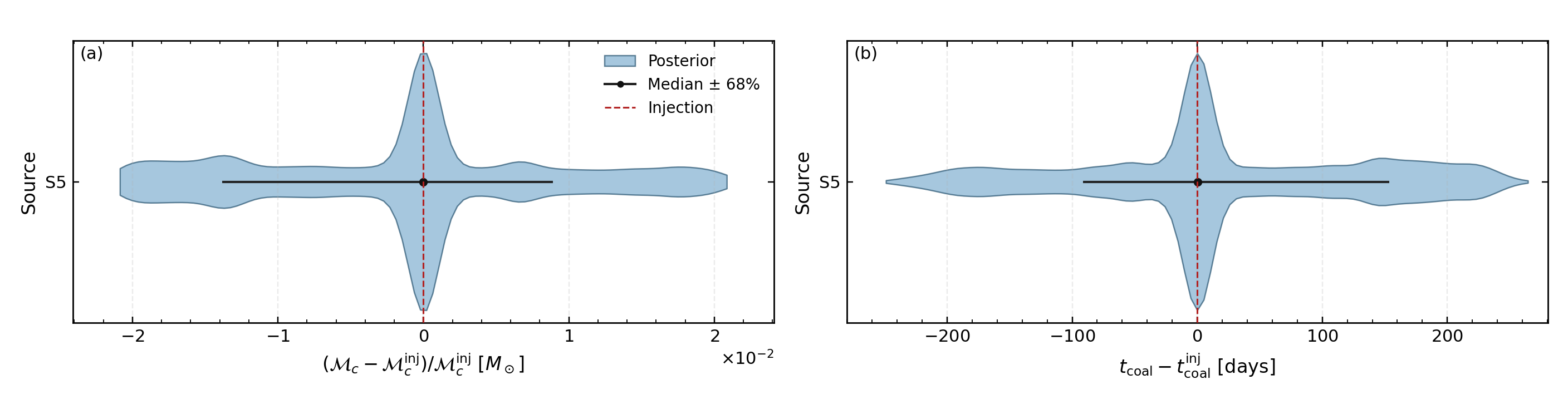}
    \caption{%
    One-dimensional posterior summaries for selected parameters of Mojito Light Source~5: chirp mass and time of coalescence.
    The vertical dashed lines show the injections.}
    \label{fig:violin_source_5}
\end{figure*}

\textit{Numerical validation.}---Figs.~\ref{fig:timescale_hierarchy},~\ref{fig:window_scan_eps}
and~\ref{fig:window_scan_delta} show all four indicators for the six sources.

In Fig.~\ref{fig:timescale_hierarchy}, evaluated at $T_\mathrm{ref}=1\,\mathrm{d}$,
the modulation estimates $\epsilon_{\mathrm{win}}^{(1)}$ and $\delta_{\Phi,2}$
remain below $10^{-2}$ throughout the signal band, with $\delta_{\Phi,2}$ lying
above $\epsilon_{\mathrm{win}}^{(1)}$ by roughly a factor of 3 in the non-oscillatory
regime and more at high frequency.
The delay indicators $\epsilon_d^{(1)}$ and $\delta_{d,2}$, obtained from
Eq.~\eqref{eq:delay_ratio}, sit one to two decades above the modulation curves,
confirming that the sky-position delay is the dominant source of approximation
error for most sources.

Fig.~\ref{fig:window_scan_eps} isolates the $T$-dependence of the two Fresnel-weighted
indicators for three window durations ($T=6\,\mathrm{h}$, $1\,\mathrm{d}$, $3\,\mathrm{d}$).
The right panel shows $\epsilon_{\mathrm{win}}^{(1)}$: it remains below
$10^{-3}$ at $T=1\,\mathrm{d}$ for all sources.
The left panel shows the dominant delay indicator $\epsilon_d^{(1)}$, which is larger
by the factor $2\pi|f|d_{\mathrm{sky,max}}$ (Eq.~\eqref{eq:delay_ratio}). Again, all sources show a satisfactory
error estimate remaining below $10^{-2}$.
Fig.~\ref{fig:window_scan_delta} shows the window-weighted delay indicator for the same three window durations.
This estimate grows linearly with $f$. The window-weighted modulation indicator is not shown as it remains constant and well below $10^{-2}$
for all sources as $|F''/F|\approx \omega_L^2$.
At $T=1\,\mathrm{d}$, $\delta_{d,2}$ stays below $10^{-2}$ for all sources;
at $T=3\,\mathrm{d}$, it approaches $\sim\!10^{-1}$ for Source~0 (the widest-band
source, spanning $0.015$--$0.2\,\mathrm{Hz}$), while the narrow-band sources
(S1--S5) remain at or below a few $\times10^{-2}$, well within the acceptable range
for parameter estimation purposes.
We also make a comparison of the STFT envelope $|\mathcal{H}(\tau,f)|$ shown on Fig.~\ref{fig:tf_local_validation}.
In panel~(a), the normalized STFT-envelope magnitudes of the numerical and analytic constructions are almost indistinguishable over the central lobe, with visible differences only in the
far wings where the STFT magnitude is already strongly suppressed. Panel~(b) quantifies this agreement: at the reference window $T_\mathrm{ref}=1\,\mathrm{d}$, the pointwise residual
remains below the $1\%$ line across the plotted range in $\delta\tau/T_f$ and is typically at the $10^{-4}$--$10^{-3}$ level. Panel~(c) shows the expected trade-off with window size
through the local mismatch between the exact and approximate reduced envelopes. For $T/T_f\lesssim 1$, the finite rectangular window dominates the shape of the STFT bin, while for
$T/T_f\gg 1$ the neglected cubic-and-higher phase terms accumulate and the mismatch rises again. The broad minimum at $T/T_f=\mathcal{O}(1)$--a few confirms that a one-day window lies
in the controlled regime for this representative source and supports the use of Eq.~\eqref{eq:stft_rectangular} as the local kernel in the subsequent LISA-response construction.

\section{LISA Response and Approximate TDI Construction}
\label{sec:lisa}

\subsection{Single-link response}

We now apply the previous formalism to a LISA-like detector.
We write the fractional laser-frequency response for one arm as
\begin{align}
    y_{ij}(t)
    &= \frac{1}{2}\frac{1}{1-\hat{k}\cdot\hat{n}_{ij}}
       \sum_{q=+,\times}
       \Bigl[
          h_q^{\mathrm{SSB}}\bigl(t-\hat{k}\cdot\hat{x}_e-L_{ij}\bigr) \nonumber\\
    &\hspace{8.5em}
          - h_q^{\mathrm{SSB}}\bigl(t-\hat{k}\cdot\hat{x}_r\bigr)
       \Bigr]\xi_{ij,q}(t),
    \label{eq:lisa_single_link}
\end{align}
where $\hat{k}$ is the propagation direction of the wave, $\hat{n}_{ij}$ is the unit vector along arm $ij$, $\hat{x}_e$ and $\hat{x}_r$ are the emitting and receiving spacecraft positions, $L_{ij}$ is the arm length, and $\xi_{ij,q}$ collects the geometric response factors for the two polarizations. The strains $h_+/h_\times$ are the ones measured in the Solar System Barycenter (SSB) frame.\cite{Marsat2018,Otto2012,tinto2021}

Equation~\eqref{eq:lisa_single_link} is already in the form of a sum of modulated and delayed signals, so each term contributes a $\Kf[G_f]$ factor via Eq.~\eqref{eq:stft_mod_delayed},
of which the expression is given by Eq.~\eqref{eq:Jkernel_main}. This immediately yields a time-frequency-domain arm response,
\begin{equation}
    \label{eq:timefreq_links}
    Y_{ij}(\tau,f)=
    \sum_{q=+,\times}
    \left[
        \mathcal{H}_{q,\mathrm{emi}}^\mathrm{SSB}(\tau,f)
        - \mathcal{H}_{q,\mathrm{rec}}^\mathrm{SSB}(\tau,f)
    \right],
\end{equation}
with
\begin{align}
    F_q(t)
    &= \frac{1}{2}\frac{\xi_{ij,q}(t)}{1-\hat{k}\cdot\hat{n}_{ij}}, \\
    d_{\mathrm{emi}}(t)
    &= -\hat{k}\cdot\hat{x}_e(t)-L_{ij}, \\
    d_{\mathrm{rec}}(t)
    &= -\hat{k}\cdot\hat{x}_r(t),
\end{align}
all implicitly incorporated in Eq.~\eqref{eq:timefreq_links}.
Note that the above expression involves the amplitudes of $\tilde{h}_+$ and $\tilde{h}_\times$, which are related to $A(f)$ and whose expressions are derived in Appendix~\ref{app:h+hx}.

\subsection{Approximate TDI construction in the time-frequency plane}

For definiteness, consider the equal-arm first-generation Michelson combination,
\begin{equation}
    \begin{split}
        X_1(t)
        &= y_{13}(t) + y_{31}(t-L/c) \\
        &\quad + y_{12}(t-2L/c) + y_{21}(t-3L/c) \\
        &\quad - y_{12}(t) - y_{21}(t-L/c) \\
        &\quad - y_{13}(t-2L/c) - y_{31}(t-3L/c).
    \end{split}
    \label{eq:X_tdi}
\end{equation}
For a constant time shift $\Delta t$, the STFT obeys
\begin{equation}
    \STFT\{t\mapsto y(t+\Delta t)\}(\tau,f)
    = e^{2i\pi f\Delta t}Y(\tau+\Delta t,f).
\end{equation}
In the present approximation we keep the phase factor but neglect the shift in the STFT time coordinate, replacing $Y(\tau+\Delta t,f)$ by $Y(\tau,f)$.
This allows the TDI combination to be written as a linear mixing of time-frequency pixels and therefore implemented efficiently as a matrix operation. The companion
paper~\cite{Ghosh2026} gives more details on this approximation.

Physically, this approximation assumes that the envelope of the time-frequency map varies slowly on the light-travel time scale $L/c$, so that the dominant effect of the delay is the phase factor. A useful rule of thumb is therefore
\begin{equation}
    |\Delta t| \ll \min\left[T,\,T_f(f)\right],
\end{equation}
which states that the neglected TDI time shift should remain small compared with the local temporal width of the STFT pixel, set here by the smaller of the imposed window duration and the intrinsic Fresnel width of the kernel. In the mHz band, the chirp time of stellar-mass black hole binaries
is generically much longer than $L/c$, whereas the comparison with the local STFT width must be checked explicitly for the chosen value of $T$. TDI2 delays are at most 7 times the light travel time of the LISA arms i.e. of the order of a minute~\cite{Shaddock2003,Tinto2004,Bayle2021,Hartwig2022};
in practice we will use window length of the order of a day, and the chirping timescale $T_f(f)$ becomes close to the minute only for frequencies above $0.1\mathrm{Hz}$.

\subsection{Implementation remarks}

The formulas above are implemented in the Python package \texttt{tfwaves} and in its JAX counterpart \texttt{jaxtfwaves}. The implementation is naturally local in the time-frequency plane: for each pixel it only requires $A(f)$, $\Phi(f)$, the first two frequency derivatives entering $t_f$ and $t_f'$, and the detector-response quantities needed to build $F$ and $d$.
The formalism also decouples the effect of delays from the waveform itself and avoids the reevaluation of its amplitude and phase at neighbouring pixels.

At a practical level, the implementation follows four steps:
\begin{enumerate}
    \item generate the frequency-domain waveform in terms of $A(f)$, $\Phi(f)$, and the derivatives needed for $t_f$ and $t_f'$;
    \item evaluate the LISA modulation and delay functions on the chosen time-frequency grid;
    \item evaluate the windowed Fresnel transform $\Kf[G_f](\tau)$ via the Fresnel moments $\widehat J_0^{(d_1)}$ and $\widehat J_1^{(d_1)}$ for each time-frequency pixel;
    \item combine the arm responses into approximate TDI channels and evaluate the likelihood in that basis.
\end{enumerate}

Fig.~\ref{fig:workflow} summarizes the complete pipeline.

\section{\label{sec:accuracy}Accuracy assessment on selected sources}

\subsection{Bayesian analysis framework}
Let us start by giving the inner product definition between to sets of signals $\mathbf{a}$ and $\mathbf{b}$:
\begin{equation}
    (\mathbf{a}|\mathbf{b}) \triangleq \frac{4}{\lVert w\rVert^2}\Re\int\limits_{f_\mathrm{min}}^{f_\mathrm{max}}\int\limits_{t_0}^{t_0+T_\mathrm{obs}}{\mathbf{A}}(\tau,\,f)\cdot \mathbf{C}^{-1}\cdot{\mathbf{B}}(\tau,\,f)^*\,\mathrm{d}\tau\,\mathrm{d}f,
    \label{eq:inner_product_tf}
\end{equation}
where $\mathbf{C}$ is the one-sided, time- and frequency-dependent noise covariance density matrix, and $\lVert w\rVert^2 \triangleq \int w^2(t)\,\dd t$.
The prefactor $1/\lVert w\rVert^2$ compensates for the window normalization, so that for noise that is stationary over the window duration, Eq.~\eqref{eq:inner_product_tf}
coincides with the usual frequency-domain inner product $4\Re\int\tilde{\mathbf{a}}\cdot\mathbf{C}^{-1}\cdot\tilde{\mathbf{b}}^*\,\dd f$; for the rectangular window of
duration $T$ it equals $T$. The sets $\mathbf{a},\,\mathbf{b}$ can represent e.g. signals from different detectors like in the LIGO-Virgo-Kagra context, or different streams of
data from a single detector like the three TDI channels in the LISA context~\cite{Marsat2021,tinto2021}. Assuming that the detector noise is a zero-mean, Gaussian continuous
random process, we can define the log-likelihood function as (up to an additive constant):
\begin{align}
    \ln\mathcal{L} & \triangleq -\frac12(d-h|d-h) \nonumber\\
                   & = -\frac12(d|d) - \frac12(h|h) + (d|h),
\end{align}
where $d=n+s$ is the measured data containing the \textit{noise} $n$ and the \textit{signal} $s$, $h$ is the \textit{template} and  where $(d|d)$ is the data signal-to-noise ratio (SNR), $(d|h)$ is the matched-filter SNR and $(h|h)$ the optimal template SNR. It is also useful to describe the log-likelihood ratio:
\begin{equation}
    \ln\Lambda \triangleq (d|h) - \frac12(h|h).
\end{equation}
The template is where the physical model enters; described with a set of parameters $\hat{\theta}$, we write $h=h(\hat{\theta})$. We will here assume that the gravitational waveform contains a single mode $h$ when considering the usual spin-weighted spherical harmonics decomposition, that we decompose as amplitude and phase:
\begin{equation}
    h(\hat{\theta}) = A(\hat{\theta})e^{-i\Phi(\hat{\theta})}.
\end{equation}
This allows to define the phase $\Phi$ of the waveform up to an additive constant term $\phi$, and we therefore define the overlap as in~\cite{Bandopadhyay2023,Bandopadhyay2024}:
\begin{multline}
    \mathcal{O}(d,h) \triangleq \underset{\phi}{\mathrm{max}}(d|he^{-i\phi}) \\
    = \frac{4}{\lVert w\rVert^2}\left|\int\limits_{f_\mathrm{min}}^{f_\mathrm{max}}\int\limits_{t_0}^{t_0+T_\mathrm{obs}}{\mathbf{D}}(\tau,\,f)\cdot \mathbf{C}^{-1}\cdot{\mathbf{H}}(\tau,\,f)^*\,\mathrm{d}\tau\,\mathrm{d}f\right|,
\end{multline}
the \textit{match} between two normalized signals $\hat{s}_1 = s_1/\sqrt{(s_1|s_1)}$ and $\hat{s}_2 = s_2/\sqrt{(s_2|s_2)}$:
\begin{equation}
    M(s_1, s_2) \triangleq \mathcal{O}(\hat{s}_1, \hat{s}_2),
\end{equation}
and the \textit{mismatch}:
\begin{equation}
    \mathcal{M}(s_1,s_2) \triangleq 1 - M(s_1,s_2).
\end{equation}
Following~\cite{Thrane2019}, we will employ the marginalization on the initial phase parameter, after which the log-likelihood function can be written as:
\begin{equation}
    \ln\mathcal{L} = -\frac12(d|d) - \frac12(h|h) + \ln I_0(\mathcal{O}(d,h)),
\end{equation}
and log-likelihood ratio:
\begin{equation}
    \ln\Lambda = \ln I_0(\mathcal{O}(d,h)) - \frac12(h|h),
\end{equation}
where $I_0$ is the first modified Bessel function of the first kind.
Numerically, we take advantage of the sparsity of the signal in the STFT plane and restrict the computation of integrals to the located track, around which we select a few frequency bins.
This means that the frequency bounds of integration depend on the considered time bin. The numerical inner product and overlap are then computed thanks to the following sums:
\begin{equation}
    \begin{split}
        &\int\limits_{f_\mathrm{min}}^{f_\mathrm{max}}\int\limits_{t_0}^{t_0+T_\mathrm{obs}}{\mathbf{A}}(\tau,\,f)\cdot \mathbf{C}^{-1}\cdot{\mathbf{B}}(\tau,\,f)^*\,\mathrm{d}\tau\,\mathrm{d}f \\
        &\quad\approx \sum\limits_{i=0}^{N_t}\sum\limits_{j=j_\mathrm{min}(i)}^{j_\mathrm{max}(i)}{\mathbf{A}}(\tau_i,\,f_j)\cdot \mathbf{C}^{-1}\cdot{\mathbf{B}}(\tau_i,\,f_j)^*\,\Delta\tau\,\Delta f,
    \end{split}
\end{equation}
where we define a set of times $\{\tau_i\}_{0\leq i\leq N_t}$ from the width $T$ of the non-overlapping rectangular windows: $\tau_i = t_0 + i\Delta\tau$ with $\Delta\tau = T$, $N_t = T_\mathrm{obs}/T$ (rounded to the closest integer value),
which also defines the frequency bins $\{f_j\}_{0\leq j\leq N_f}$, $f_j = j\Delta f$ with $\Delta f = 1/T$, $N_f = f_\mathrm{Nyq}T = \frac{T}{2 \delta t}$ with $\delta t$
the sampling interval of the signal's time series. For the rectangular window, $\lVert w\rVert^2 = 1/T$ and $\Delta\tau\,\Delta f = 1$, so that the inner product reduces to
\begin{equation}
    (\mathbf{a}|\mathbf{b}) \approx 4T\,\Re\sum\limits_{i=0}^{N_t}\sum\limits_{j=j_\mathrm{min}(i)}^{j_\mathrm{max}(i)}{\mathbf{A}}(\tau_i,\,f_j)\cdot \mathbf{C}^{-1}\cdot{\mathbf{B}}(\tau_i,\,f_j)^*.
\end{equation}

\begin{table*}[htbp]
    \centering
    \resizebox{\textwidth}{!}{%
    \begin{tabular}{lrrrrrr}
    \toprule
    Parameter & Source~0 & Source~1 & Source~2 & Source~3 & Source~4 & Source~5 \\
    \midrule
    Mass 1 $m_1$ [$\Msol$]                    &  71.058   &  37.410   &  76.848   &  43.586   &  94.328   &  58.449   \\
    Mass 2 $m_2$ [$\Msol$]                    &  66.194   &  36.002   &  72.149   &  43.316   &  73.448   &  51.926   \\
    Spin 1 $\chi_1$                                &   0.039909 &   0.14328  &   0.33789  &   0.21125  &   0.20595  &  -0.19450  \\
    Spin 2 $\chi_2$                                &   0.82517  &   0.36002  &   0.21199  &   0.090458 &   0.044782 &   0.052145 \\
    Distance $d_L$ [Mpc]                       & 368.64    &  82.589   & 170.46    & 148.50    & 547.12    & 273.64    \\
    InitialFrequency $f_\mathrm{start}$ [Hz]                &   0.015265 &   0.010477 &   0.0055310&   0.015292 &   0.0070279&   0.0070259\\
    RightAscension $\alpha$ [rad]                 &   6.0494  &   3.2587  &   3.1718  &   0.97136 &   5.9279  &   3.0426  \\
    Declination $\delta$ [rad]                    &   1.3000  &   0.32080 &   0.44918 &   0.11873 &  -0.00052213&  -1.2281  \\
    Polarization $\Psi$ [rad]                   &   2.1162  &   1.3289  &   2.0693  &   1.1379  &   1.9066  &   1.7773  \\
    InitialPhase $\Phi_0$[rad]                   &  -3.0522  &  -1.0761  &  -1.4310  &  -0.70866 &   3.1113  &   1.0714  \\
    Inclination $\iota$ [rad]                    &   2.7664  &   0.60480 &   2.0371  &   2.0362  &   2.7961  &   2.6773  \\
    Redshift  $z$                 &   0.078677 &   0.018403 &   0.037454 &   0.032740 &   0.11404  &   0.059196 \\
    \bottomrule
    \end{tabular}%
    }
    \caption{Mojito Light SBHB catalogue.}
    \label{tab:cat_params}
\end{table*}

\begin{table}[htbp]
    \centering
    \begin{tabular}{c cccccc}
        \toprule
        \textbf{Source} &
        Match & Mismatch & $\mathrm{SNR}_\mathrm{data}$ & $\mathrm{SNR}_\mathrm{model}$ \\
        \midrule
        0 & 0.9757 & 0.0243 & 15.82 & 15.78 \\
        1 & 0.9754 & 0.0246 & 18.90 & 18.87 \\
        2 & 0.9490 & 0.0510 & 11.68 & 11.66 \\
        3 & 0.9983 & 0.0017 & 11.88 & 11.85 \\
        4 & 0.9695 & 0.0305 &  9.74 &  9.72 \\
        5 & 0.9554 & 0.0446 &  8.23 &  8.22 \\
        \bottomrule
    \end{tabular}%
    \caption{SBHB validation summary.}
    \label{tab:sbhb_validation}
\end{table}
    
\subsection{Mojito Light data reproduction}
The first validation step of the formalism is the reproduction of the data. We use the catalogue parameters displayed in Table~\ref{tab:cat_params} to generate AET TDI channels in
time-frequency and compute the match and mismatch of the resulting waveform against the noiseless signal.
We visually compare the output of the approximate signal with
the Mojito Light signal for source 3 in the time-frequency plane in Fig.~\ref{fig:heatmap_tf_plane}. We compute, for all sources, the (mis)match of the generated template against the data as
well as a comparison of the SNR of the data vs the template, which are reported in Table~\ref{tab:sbhb_validation}. All sources have a mismatch of $\lesssim 5\%$ and their SNR is reproduced
within $0.2\%$, a more than acceptable level~\cite{Lindblom2008}.

\subsection{Mojito Light data parameter estimation}

We perform Bayesian parameter estimation using a Metropolis-Hastings MCMC
sampler. Specifically, we employ the \texttt{jexplore}~\cite{jexplore} ensemble sampler,
which uses stretch moves~\cite{Goodman2010} and differential evolution proposals~\cite{terBraak2006} to explore the posterior
efficiently in high-dimensional parameter spaces. The sampler is initialized from the
injection parameters with small random perturbations to properly seed the proposal
distribution.

We sample over the following eleven parameters:
\begin{itemize}
    \item the chirp mass $\Mc = \frac{(m_1m_2)^{3/5}}{(m_1+m_2)^{1/5}}$,
    \item the symmetric mass ratio $\eta = \frac{m_1m_2}{(m_1+m_2)^2}$,
    \item the Post-Newtonian leading-order in phase spin parameter
          $\chi_{\mathrm{PN}} = \chi_p - \frac{38\eta}{113}(\chi_1 + \chi_2)$,
          where $\chi_p = \frac{m_1\chi_1 + m_2\chi_2}{m_1+m_2}$,
          normalized to $[-1,1]$:
          $\hat{\chi} = \frac{\chi_{\mathrm{PN}}}{1-76\eta/113}$,
    \item the second mass-weighted spin parameter
          $\chi_m = \frac{m_1\chi_1 - m_2\chi_2}{m_1+m_2}$,
    \item the luminosity distance $d_L$,
    \item the initial frequency $f_\mathrm{start}$,
    \item the inclination angle $\iota$,
    \item the initial phase $\Phi_0$,
    \item the right ascension $\alpha$ and declination $\delta$,
    \item the polarization angle $\Psi$.
\end{itemize}

The initial phase $\Phi_0$ is analytically marginalized over following
\cite{Thrane2019}, removing one sampling dimension and improving chain mixing.
We adopt uniform priors on the component masses $m_1$, $m_2$ (converted to priors on
$\Mc$ and $\eta$ \textit{via} the Jacobian of the transformation), on the spin parameters
$\chi_1$, $\chi_2$, on the time of coalescence $t_c$ (mapped to $f_\mathrm{start}$
through the waveform phase information), on the Euclidean volume element
(i.e., a uniform prior on $d_L^3$), on $\cos\iota$, on the sky angles $\alpha$ and
$\sin\delta$, and on the polarization $\Psi$.
The prior ranges are summarized in Table~\ref{tab:prior_ranges}.
The ranges have been chosen to be narrow around the injection values, consistent with
the assumption that a preceding search step has already located the approximate source
position in parameter space. We note that this search step needs most importantly to
narrow down the range on the chirp mass, and secondly on the time to coalescence.

We perform runs on both noiseless and noisy data.
The waveform template is evaluated using \texttt{IMRPhenomD}~\cite{Khan2016,Husa2016},
for which a fast JAX implementation is available in the \texttt{ripplegw}~\cite{Edwards2023}
package.
Although the Mojito Light injections were generated using \texttt{pyEFPE}~\cite{pyEFPE2023},
we use \texttt{IMRPhenomD} for convenience, following earlier work with the
\texttt{lisabeta}~\cite{Marsat2018,Marsat2021} pipeline; it has been verified that for the circular,
non-precessing systems in the Mojito Light catalogue the two waveform models agree closely.
The likelihood is evaluated in the AET TDI basis, summing the phase-marginalized
log-likelihood contributions across the three TDI channels following the inner product
framework of~\cite{Christensen2022}.
When analyzing the noisy Mojito Light data, we apply a high-pass filter below
10~µHz to suppress low-frequency artifacts arising
from the orbital motion of the LISA constellation~\cite{Martens2021}.
The noise covariance matrix time-frequency estimates provided in the Mojito Light dataset
are used to compute the inner products.
\begin{table}[htbp]
    \centering
    \begin{tabular}{cc}
        \toprule
        \textbf{Source} & $\ln\mathcal{B}_{sn}$ \\
        \midrule
        0 & 63.18 \\
        1 & 124.43 \\
        2 & 18.92 \\
        3 & 24.06 \\
        4 & 7.59 \\
        5 & 0.978 \\
        \bottomrule
    \end{tabular}
    \caption{Log Bayes factors $\ln\mathcal{B}_{sn}$ (Eq.~\eqref{eq:bayes_factor})
    for the signal-plus-noise vs.\ noise-only model comparison for each Mojito Light source,
    estimated by thermodynamic integration (Eq.~\eqref{eq:TI}) over the parallel-tempered~\cite{Swendsen1986,Earl2005}
    \texttt{jexplore} chains on the noisy data runs.
    Positive values favor $\mathsf{H}_s$; the noise-only log evidence is set to zero in
    the shifted-likelihood convention (see text).}
    \label{tab:bayes_factors}
\end{table}

\begin{figure*}[htbp]
    \centering
    \includegraphics[width=.8\textwidth]{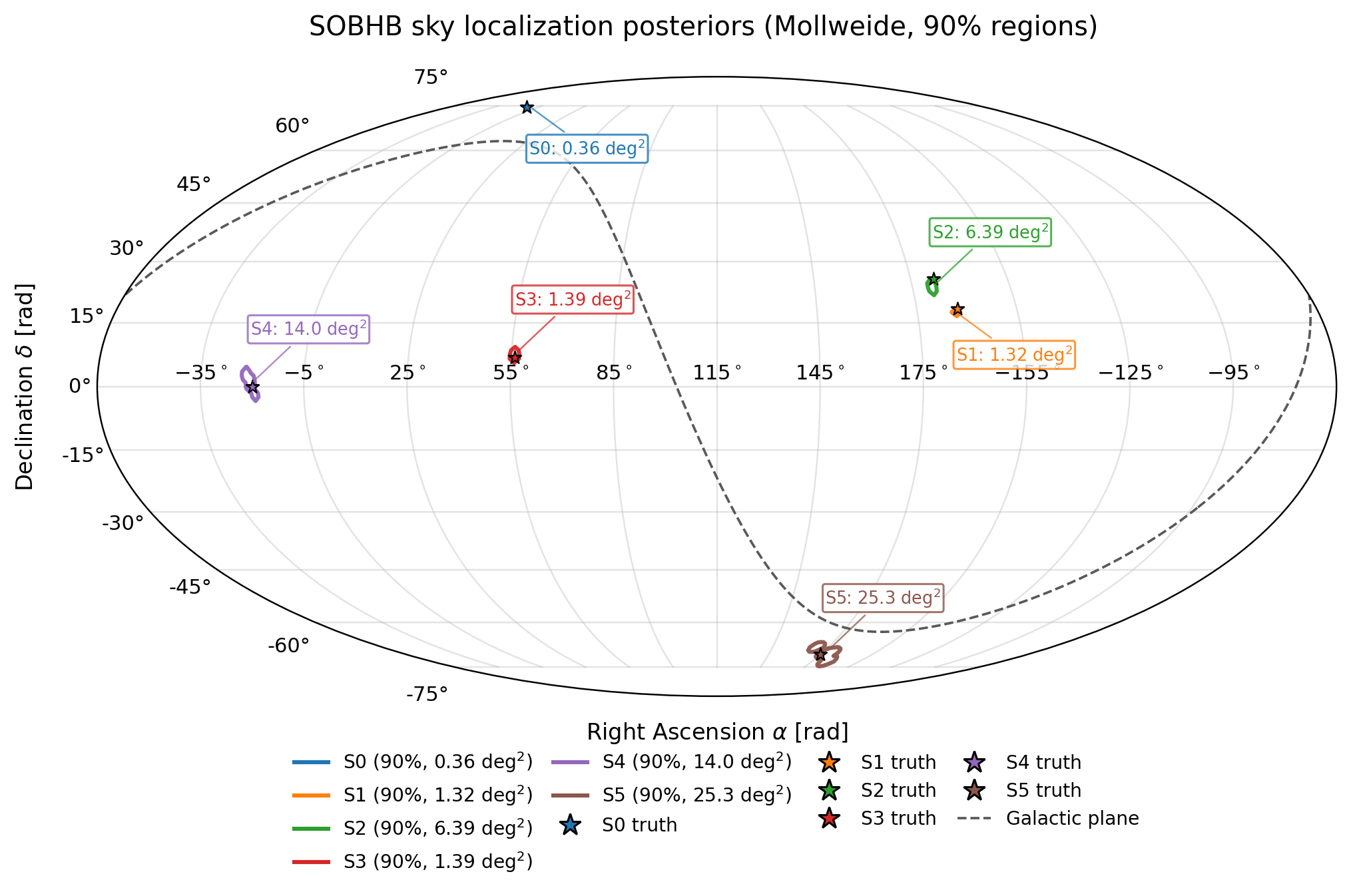}
    \caption{Sky-localization posteriors for the six Mojito Light sources in noisy data. The map
    shows the reconstructed sky positions in $(\alpha,\delta)$ together with the injected source locations.}
    \label{fig:skymap}
\end{figure*}

We find satisfactory posterior recovery for all six Mojito Light sources.
Corner plots for Source~0 (Fig.~\ref{fig:corner_source0} and~\ref{fig:corner_source0_noisy}) illustrate the typical
posterior correlations: the strongest degeneracy appears between luminosity distance
and inclination angle, while the chirp mass and sky localisation are considerably better constrained.
The comparison between the noiseless (Fig.~\ref{fig:corner_source0}) and noisy
(Fig.~\ref{fig:corner_source0_noisy}) runs demonstrates that the STFT-based likelihood
handles noise without any modification. Usual frequency-domain approaches for such long-lived signals could not
rely on the full numerical Fourier grid that is much too dense: a signal of 2 yrs yields a frequency step in the Fourier space
$\Delta f = 1/ 2\,\mathrm{yr} \sim 10^{-8} \,\mathrm{Hz} \ll 10\,\mathrm{mHz}$: all inner products would therefore cost $\mathcal{O}(10^8)$, which
completely prohibits millions of evaluations of inner products to compute likelihoods. Earlier studies therefore resorted to polynomial interpolation of the signal on a
coarser frequency grid~\cite{Marsat2021,Toubiana2020,Buscicchio2021}, which works perfectly for noiseless data but breaks completely when noise is added as it is not smooth. Here, using a time-frequency representation
yields a frequency step in the Fourier space that is much bigger, $\Delta f \sim 1/ 1\,\mathrm{day} \sim 10^{-5}\,\mathrm{Hz}$, combined with the compact representation of the signal,
allows to compute inner products without any further approximation than the time-frequency discretization, which allows to encapsulate the noise at no additional cost.
Comparisons of one-dimensional posteriors across all sources are shown in
Figs.~\ref{fig:violin_sources} and~\ref{fig:violin_source_5}. For sources 0 to 4, the chirp mass $\Mc$ is recovered within 0.02\% of the injection value
at 90\% credible interval. The time of coalescence of the sources is predicted at the hour precision, and the luminosity distance is always within the 68\% credible interval of the
posterior, except for Source~3 which has a multimodal posterior in $(d_L,\,\cos\iota)$, although one of the modes is centered on the injection value. We note that the best-constrained
luminosity distance is the one of the source that has the biggest SNR. We finally note that we recover a measurement of $\hat\chi$ only for the multiband Source~0; all other sources are
too far away from merger. The parameters of Source~5, which has an SNR close to 8, were harder to estimate. We see on Fig.~\ref{fig:violin_source_5} that its posterior is very broad,
as the sampler spent a lot of time "sampling the noise" i.e. away from high-likelihood regions. We still find a measurement of the chirp mass within 1\% and of the time of coalescence within
20 days.
Sky localization posteriors are shown in Fig.~\ref{fig:skymap}. The sources with the highest SNR and which chirp the strongest are the best-constrained, and sources 4 and 5 which are very
monochromatic and have an SNR below 10 are more broadly localized.
Finally, we note that, using the auto-correlation length of the cold chains of our MCMC runs, we determined that sources 0 to 5 have respectively $1.0\times10^5$, $2.7\times10^5$,
$2.2\times10^4$, $2.8\times10^4$, $2.1\times10^4$ and $4.2\times10^4$ independent samples for the displayed, measured parameters. The convergence of the chains was also checked using
the Gelman-Rubin test~\cite{Gelman1992}. Finally, we give details on the computational cost in App.~\ref{app:computecost}

The signal-versus-noise model comparison is quantified through the log Bayes factor
\begin{equation}
    \ln \mathcal{B}_{sn}
    = \ln \frac{P(d|\mathsf{H}_s)}{P(d|\mathsf{H}_n)}
    = \ln Z_s - \ln Z_n,
    \label{eq:bayes_factor}
\end{equation}
where $\mathsf{H}_s$ is the signal-plus-noise hypothesis, $\mathsf{H}_n$ is the
noise-only hypothesis, and $Z_{s/n}$ denote the respective Bayesian evidences.
We estimate $\ln Z_s$ by thermodynamic integration over the parallel-tempered~\cite{Swendsen1986,Earl2005} chains
produced by \texttt{jexplore}~\cite{jexplore}.
Each temperature $\beta\in[0,1]$ contributes a mean log-likelihood
$\langle\ln\mathcal{L}\rangle_\beta$, and the log evidence is recovered from
\begin{equation}
    \ln Z_s = \int_0^1 \langle\ln\mathcal{L}\rangle_\beta\,\dd\beta,
    \label{eq:TI}
\end{equation}
approximated numerically using the temperature ladder of the sampler.
We set $\ln Z_n = 0$
\footnote{A correct approach would require to sample a noise-only stream of data, but since we have only a single noise realization, the value of $\ln Z_n$ would be the same across all sources.}
, so $\ln \mathcal{B}_{sn} = \ln Z_s$ directly.
The resulting log Bayes factors are reported in Table~\ref{tab:bayes_factors}.

Five of the six sources yield $\ln\mathcal{B}_{sn} \gg 1$, with values spanning
$7.6$ to $124$, confirming decisive preference for the signal hypothesis in line
with their matched-filter SNRs (Table~\ref{tab:sbhb_validation}).
The ordering broadly follows the SNR: Source~1 ($\mathrm{SNR}\approx18.9$) gives
the largest Bayes factor ($\ln\mathcal{B}_{sn}\approx124$), while Sources~2--4
cluster in the range $8$--$25$ at intermediate SNR.
Source~5, the faintest source in the catalogue ($\mathrm{SNR}\approx8.2$),
gives $\ln\mathcal{B}_{sn}\approx0.98$, which falls on the boundary between
the ``not significant'' and ``positive evidence'' regions of the Jeffreys scale~\cite{Christensen2022}.
This weak detection confidence at SNR$\approx 8$ is expected and does not reflect
a failure of the approximation: the parameter posteriors for this source remain
well-shaped and centered on the injection.

\begin{table}[htbp]
    \centering
    \begin{tabular}{cc}
        \toprule
        Parameter &
        Prior range  \\
        \midrule
        $\Mc\,(\Msol)$ & $[\mathcal{M}_{c,\mathrm{inj}}-1,\mathcal{M}_{c,\mathrm{inj}}+1]$ \\
        $\eta$ & $[0.0357, 0.25]$ \\
        $\chi_\mathrm{PN}$ & $[-1,1]$ \\
        $\chi_m$ & $[-1,1]$ \\
        $t_c$ (months) & $[t_{c,\mathrm{inj}}-1, t_{c,\mathrm{inj}}+1]$ \\
        $d_L\,(\mathrm{Mpc})$ & $[10, 800]$ \\
        $\cos\iota$ & $[-1,1]$ \\
        $\alpha$ & $[0,2\pi]$ \\
        $\sin\delta$ & $[-1,1]$ \\
        $\Psi$ & $[0,2\pi]$ \\
        $\Phi_0$ & $[0,2\pi]$ \\
        \bottomrule
    \end{tabular}%
    \caption{Prior ranges for sampled parameters. The lowest bound of $\eta$ has been chosen from the range on $m_1$, $m_2\in[5,130]\Msol$
    with $m_1=130\Msol$ and $m_2=5\Msol$.}
    \label{tab:prior_ranges}
\end{table}

\section{\label{sec:conclusion}Conclusions}

We have presented an analytic method to compute the Short-Time Fourier Transform of the
LISA gravitational-wave response directly from a frequency-domain waveform
$\tilde{h}(f)=A(f)e^{-i\Phi(f)}$.  The approximation rests on a local quadratic expansion
of the Fourier phase, which produces a Fresnel-type kernel that captures the time-frequency
localization of the signal without requiring an inverse Fourier transform or numerical
windowing.  The LISA single-link response, including the antenna-pattern modulation and the
SSB geometric delay, is incorporated by linearizing these slowly varying functions over each
STFT window, yielding the closed-form Fresnel moments $\widehat{J}_0^{(d_1)}$ and
$\widehat{J}_1^{(d_1)}$ (Eq.~\eqref{eq:shifted_centered_moments}).  The linearization
errors are quantified by dimensionless indicators $\delta_{\Phi,2}$,
$\epsilon_{\mathrm{win}}^{(1)}$, $\delta_{d,2}$, and $\epsilon_d^{(1)}$
(Sec.~\ref{sec:timescale_check}), which remain below 1\% across the mHz band for all six
Mojito Light sources.

Applied to the six Mojito Light SBHB catalogue sources (masses $30$--$90\,\Msol$, mHz
band), the time-frequency LISA response achieves mismatches below 5\% against the catalogue
signal and reproduces the signal-to-noise ratio within 0.2\%
(Table~\ref{tab:sbhb_validation}).  Full Bayesian parameter estimation with the
\texttt{jexplore}~\cite{jexplore} ensemble sampler recovers the source parameters
consistently across noiseless and noisy data runs.  Chirp mass and sky localization are
particularly well constrained; the distance--inclination degeneracy remains.

Several extensions are natural.  First, the current implementation uses IMRPhenomD
\cite{Husa2016,Khan2016} for algebraic simplicity; integrating waveform models that
provide separate amplitude and phase outputs more naturally for eccentric, precessing and generally higher-mode
systems, such as \texttt{pyEFPE}~\cite{pyEFPE2023} or Ref.~\cite{Moore2016}, would extend the applicability to more
generic SBHB configurations.  Then, the approximate TDI construction currently neglects
the shift of the STFT support by the light-travel delays. It is in principle possible to inject Eq.~\eqref{eq:stft_mod_delayed}
in the TDI variable definitions (see Eq.~\eqref{eq:X_tdi}) to express the TDI channels directly in time-frequency domain,
but the tedious calculations and good results of the present approximation convinced us to push this to future improvements of~\texttt{(jax)tfwaves}.
Another natural extension of the formalism would be to incorporate other windows that are more localized in frequency, like the Tukey window. This one would
be the most natural choice after the rectangular as it involves a constant segment and cosines, which will be easily integrable
against the complex exponentials of the Fresnel kernels.
Finally, applying the framework to overlapping sources or to a simultaneous multi-source analysis is a natural next step toward
a realistic LISA global fit. We note here that the previously published global-fit pipelines~\cite{Littenberg2023, Deng2025, strub_global_2024, katz_efficient_2025}
would only include supermassive black holes and galactic binaries, which means that no global fit including SBHBs has been demonstrated yet at the time of writing,
although work is in progress.
This work is included in the ongoing effort at APC, Paris, to develop a global-fit pipeline, and future effort will also be directed towards the search problem~\cite{Bandopadhyay2023,BandopadhyayMoore2024GPU,Bandopadhyay2024,Bandopadhyay2025,Fu2025,Zhang2024},
i.e. finding an acceptable prior range where it is believed that a source could lie starting from the very wide astrophysical priors.

\section*{Data availability statement}
The \texttt{tfwaves} and \texttt{jaxtfwaves} Python packages are publicly available at~\url{https://gitlab.in2p3.fr/lisa-apc/tfwaves} and~\url{https://gitlab.in2p3.fr/servignat/jaxtfwaves}. MCMC runs were performed using the jexplore~\url{https://gitlab.in2p3.fr/lisa-apc/jexplore} sampler. The waveform generator, \texttt{ripplegw}, is available at~\url{https://github.com/tedwards2412/ripple/tree/main}. The plots of the present manuscript were generated
using \texttt{jaxtfwaves} version 0.4.1. All the data that support the findings of this paper are available upon reasonable request from the authors.

\begin{acknowledgments}
The authors acknowledge financial support from the Centre national d’études spatiales (CNES), France (ROR: https://ror.org/04h1h0y33), within the framework of the LISA
space mission.

SG acknowledges financial support from the Université Paris Cité - National University of Singapore (Paris-NUS) doctoral fellowship, Paris-NUS research grant 2024-01-RESEARCH/UPCité-NUS (IdEx code ANR-18-IDEX-0001).

GS thanks Diganta Bandopadhyay, Sylvain Marsat, Stanislav Babak and the APC LISA data analysis team for fruitful discussions and suggestions.

All MCMC runs have been performed using the H100 GPUs available at the Centre de Calcul de l'IN2P3 in Villeurbanne, France.

This material is based upon work carried out within the LISA science ground segment distributed data processing
center (DDPC). The authors gratefully acknowledge the DDPC for scientific input, technical support, and the Common Dataset 1 Light.

The authors declare the use of Claude Code in the research and writing of the manuscript. All generated code and text has been carefully reviewed.
\end{acknowledgments}

\appendix
\section{Expression of $\tilde{h}_+$ and $\tilde{h}_\times$ $(2,\,\pm2)$ modes in source frame and SSB frame.}
\label{app:h+hx}

Let's start from the decomposition of the strain observables on spin-weighted spherical harmonics:
\begin{equation}
    h(t) = h_+(t) - ih_\times(t) = \sum_{\ell m}{}_{-2}Y_{\ell m}h_{\ell m}(t).
\end{equation}
This expression implies that, in time domain, $h_+(t) = \Re(h)(t)$ and $h_\times(t) = -\Im(h)(t)$. In frequency domain, this becomes
\begin{equation}
    \tilde{h}(f) = \tilde{h}_+(f) - i\tilde{h}_\times(f),
\end{equation}
but now extracting $\tilde{h}_{+/\times}$ has to be done with
\begin{align}
\label{eq:h-to-polarizations}
    \tilde{h}_+(f) & = \frac{1}{2}\left(\tilde{h}(-f)^{\ast} + \tilde{h}(f) \right), \\
    \tilde{h}_\times(f) & = \frac{1}{2i}\left(\tilde{h}(-f)^{\ast} - \tilde{h}(f) \right).
\end{align}
The work of the present study has been carried using IMRPhenomD that only includes $\ell=|m|=2$ modes. Using symmetry properties of $h_{2,\pm2}(t)$ and of spherical harmonics we obtain:
\begin{align}
    \tilde{h}_+(f) & = \tilde{h}_{22}(f) K_{22}^+ + \tilde{h}_{22}(-f)^* K_{22}^{+*}, \\
    \tilde{h}_\times(f) & = \tilde{h}_{22}(f) K_{22}^\times + \tilde{h}_{22}(-f)^* K_{22}^{\times *},
\end{align}
where
\begin{align}
    K_{22}^+ & = \frac12\left({}_{-2}Y_{22} + {}_{-2}Y_{2,-2}^*\right), \\
    K_{22}^\times & = \frac{i}{2}\left({}_{-2}Y_{22} - {}_{-2}Y_{2,-2}^*\right).
\end{align}
For non-precessing systems, the mode $\tilde{h}_{22}(f)$ is assigned support only for $f < 0$, while $\tilde{h}_{2,-2}(f)$ carries the physical information for $f > 0$, ensuring the reality of the time-domain strain. Using the IMRPhenomD waveform $\tilde{h}_{2,-2}(f) = A(f)e^{-i\Phi(f)}$, this further simplifies the above expressions to
\begin{align}
    \tilde{h}_+(f) = A_+(f)e^{-i\Phi_+(f)}, \\
    \tilde{h}_\times(f) = A_\times(f)e^{-i\Phi_\times(f)},
\end{align}
where
\begin{equation}
    \Phi_+(f)=\Phi_\times(f) = \Phi(f),
\end{equation}
\begin{equation}
    A_{+/\times}(f) = K_{+/\times}(f)A(|f|),
\end{equation}
and
\begin{equation}
    K_{+/\times}(f) = \left\{\begin{array}{cc}
        K_{22}^{+\times*} & \mbox{ if } f>0,  \\
        K_{22}^{+/\times} & \mbox{ if } f<0. 
    \end{array}\right.
\end{equation}
We can finally write the source-frame waveform in frequency domain
\begin{align}
    \tilde{h}(f) & = \tilde{h}_+(f) - i\tilde{h}_\times(f) \nonumber \\
         & = A(|f|)\left[K_+(f) - iK_\times(f)\right]e^{-i\Phi(f)}.
\end{align}
The arm response makes use of the strain in the SSB frame. The transformation from source frame to SSB frame is, given the polarization angle $\Psi$:
\begin{equation}
    h_\mathrm{SSB}(t) = e^{-2i\Psi}h(t),
\end{equation}
which leads to the following expressions in the frequency domain:
\begin{align}
    \tilde{h}_+^\mathrm{SSB}(f) & = \frac12A(|f|)\left\{\left[K_+(-f) - i K_\times(-f)\right]^*e^{2i\Psi} \right. \nonumber \\
        & \left.+ \left[K_+(f)-iK_\times(f)\right]e^{-2i\Psi}\right\}e^{-i\Phi(f)} \\
    \tilde{h}_\times^\mathrm{SSB}(f) & = \frac{1}{2i}A(|f|)\left\{\left[K_+(-f) - i K_\times(-f)\right]^*e^{2i\Psi} \right. \nonumber \\
        & \left.- \left[K_+(f)-iK_\times(f)\right]e^{-2i\Psi}\right\}e^{-i\Phi(f)}
\end{align}

\section{Computational cost of likelihood evaluations with \texttt{jaxtfwaves}}
\label{app:computecost}

We report here the wall-clock time needed to evaluate the phase-marginalized log-likelihood
of Sec.~\ref{sec:accuracy} with \texttt{jaxtfwaves}, for Source~0 of the Mojito Light dataset.
In the parameter estimation runs, \texttt{jexplore} evaluates the likelihood of all the chains
of the ensemble at once: the likelihood is vectorized over chains with \texttt{jax.vmap}, and
the sampler step is compiled by XLA into a single program executed on the GPU. Since parallel
tempering evolves one ensemble of walkers per temperature, the number of chains evaluated
together is the number of walkers times the number of temperatures; our runs use 24 walkers
and 5 temperatures, i.e.\ $N=120$ chains.

The benchmark reproduces this setting: $N$ copies of the injection parameters are evaluated in a
single vectorized call, run inside the same kind of compiled loop as in the sampler, in double
precision. The one-off compilation cost is excluded, and each value is the average over ten
repetitions, with a scatter below $3\%$. Tab.~\ref{tab:computecost} gives the results on the two GPU models available at the
Centre de Calcul de l'IN2P3: an NVIDIA H100 NVL, used for all the runs of this paper, and an
NVIDIA V100.

\begin{table}[htbp]
    \centering
    \begin{tabular}{rrrrr}
        \toprule
         & \multicolumn{2}{c}{V100} & \multicolumn{2}{c}{H100 NVL} \\
        \cmidrule(lr){2-3}\cmidrule(lr){4-5}
        $N$ & total [ms] & per chain [ms] & total [ms] & per chain [ms] \\
        \midrule
        1    & 23.7  & 23.7 & 25.3  & 25.3  \\
        10   & 39.7  & 3.97 & 26.2  & 2.62  \\
        20   & --    & --   & 27.5  & 1.37  \\
        50   & 34.3  & 0.69 & 43.2  & 0.86  \\
        100  & --    & --   & 60.6  & 0.61  \\
        120  & 52.1  & 0.43 & 76.8  & 0.64  \\
        150  & --    & --   & 91.2  & 0.61  \\
        200  & 69.5  & 0.35 & 105.4 & 0.53  \\
        250  & --    & --   & 126.0 & 0.50  \\
        300  & --    & --   & 140.3 & 0.47  \\
        400  & --    & --   & 192.5 & 0.48  \\
        500  & 134.4 & 0.27 & 57.3  & 0.11  \\
        1000 & 242.6 & 0.24 & 85.3  & 0.085 \\
        \bottomrule
    \end{tabular}
    \caption{Wall-clock time of one vectorized evaluation of the \texttt{jaxtfwaves} log-likelihood
    for $N$ chains (Source~0), as executed in the \texttt{jexplore} sampler, on NVIDIA V100 and
    H100 NVL GPUs, together with the corresponding time per chain. The production runs use
    $N=120$ (24 walkers $\times$ 5 temperatures). Dashes indicate values not measured.}
    \label{tab:computecost}
\end{table}

For the production setting, $N=120$, one evaluation of the likelihood for the whole ensemble
takes $77$~ms on the H100, i.e.\ $0.64$~ms per likelihood evaluation, so that $10^6$
likelihood evaluations cost about $10$~minutes of GPU time. The fixed cost of a call,
$\approx 25$~ms, dominates for small ensembles: the time is almost independent of $N$ up to
$N\approx 20$ on the H100. Larger ensembles are therefore much cheaper \emph{per chain}, down to
$0.24$~ms on the V100 and $0.085$~ms on the H100 for $N=1000$, which makes it inexpensive time-wise to
add walkers or temperatures to the ladder, although it comes at the cost of a higher memory footprint.
The total time is not strictly monotonic in $N$: on the H100 it grows almost linearly from
$N\approx 20$ to $N=400$, then drops by a factor of about 3 between $N=400$ and $N=500$, so that
500 chains are evaluated faster than 120. This is because the XLA compiler selects different GPU
kernels depending on the batch size; the drop is reproducible, appears in both execution modes, and is not due to
measurement noise. Compiling the whole step into a single program makes a difference in the measurement: when the same
vectorized likelihood is instead executed operation by operation, each operation being
launched separately from Python, the wall time on the H100 is $1.5$ to $4$ times higher ($182$~ms instead of
$77$~ms at $N=120$).

\bibliography{apssamp}%

\end{document}